\documentclass[pdflatex,sn-mathphys-ay]{sn-jnl}

\usepackage{graphicx}
\usepackage{multirow}
\usepackage{amsmath,amssymb,amsfonts}
\usepackage{amsthm}
\usepackage{mathrsfs}
\usepackage[title]{appendix}
\usepackage{xcolor}
\usepackage{textcomp}
\usepackage{manyfoot}
\usepackage{booktabs}
\usepackage{algorithm}
\usepackage{algorithmicx}
\usepackage{algpseudocode}
\usepackage{listings}
\usepackage[utf8]{inputenc}

\theoremstyle{thmstyleone}
\newtheorem{theorem}{Theorem}
\newtheorem{proposition}[theorem]{Proposition}
\newtheorem{lemma}[theorem]{Lemma}
\newtheorem{corollary}[theorem]{Corollary}

\theoremstyle{thmstylethree}
\newtheorem{definition}[theorem]{Definition}

\theoremstyle{thmstyletwo}

\begin{document}

\title{A Mathematical Framework for Logical Consistency in Rule-Based Data Editing}

\author*[]{\fnm{Pierpaolo} \sur{Massoli}}
\email{pimassol@istat.it}

\affil*[]{
  \orgdiv{Directorate for Methodology and Statistical Process Design (DCME)},
  \orgname{Italian National Institute of Statistics (ISTAT)},
  \orgaddress{
    \street{Via Cesare Balbo 16},
    \city{Rome},
    \postcode{00184},
    \country{Italy}
  }
}

\abstract{
Rule-based data editing is a fundamental aspect of official statistics
and structured dataset management, where logical rules define
admissible data configurations and identify inconsistent records.
While the Fellegi-Holt paradigm provides the theoretical foundation
for record-level data editing, the formal properties of rule
systems generated by structural variable dependencies require deeper
investigation. This paper proposes a mathematical framework for
representing and analyzing logical rule systems in structured datasets
driven by deterministic dependencies. Taking survey questionnaire
routing into account as a well-established motivating example, the framework models
dependency structures as directed acyclic graphs and derives a
canonical set of logical implications from their incidence
representation. The methodology incorporates both structural routing
constraints and explicit semantic validation rules into a unified Horn
theory. 
The theoretical results establish semantic soundness and
completeness, distinguish the structural minimality of the indexed
representation from clause-level logical irredundancy, and show that
consistency can be verified without explicitly materializing the full
deductive closure. 
Empirical tests on representative dependency structures
support these formal findings and illustrate their practical
verification. By providing a formal characterization of the rule
systems underlying data validation, this framework generalizes beyond
questionnaire modeling to broader structured data environments,
offering a rigorous foundation for automated consistency checking and
data editing.
}

\keywords{
Directed Acyclic Graphs,
Horn Clauses,
Logical Implications,
Consistency Checking,
Minimal Rule Sets,
Official Statistics
}

\maketitle

%%%%%%%%%%%%%%%%%%%%%%%%%%%%%%%%%%%%%%%%%%%%%%%%%%%%%%%%%%%%%%%%%%%%%%%%%%%%%%
%% SECTION 1: INTRODUCTION
%%%%%%%%%%%%%%%%%%%%%%%%%%%%%%%%%%%%%%%%%%%%%%%%%%%%%%%%%%%%%%%%%%%%%%%%%%%%%%

\section{Introduction}

Structured data collection is one of the principal means of producing
information in official statistics, particularly through
questionnaire-based surveys. 
In these surveys, the information
collected through one item frequently determines which subsequent
questions must be asked and which become structurally inapplicable.
This mechanism, commonly referred to as questionnaire \textit{routing}
or skip patterns, defines the admissible paths through the
questionnaire and, consequently, the logical structure of the data
that may be observed \citep{Fagan1988}. 
The close correspondence between questionnaire items and the dataset
variables that store the resulting information supports a broader
formulation. The framework developed in this study applies to
structured datasets whose admissible records are determined by
structural relationships and deterministic logical dependencies among
variables known \textit{a priori}. Questionnaire routing provides a
well-established motivating example of this general class of
dependency systems and connects questionnaire modelling with
rule-based data editing. 
Routing structures play a central role throughout the statistical
production process. During data collection, they guide respondents
through admissible questionnaire paths and prevent logically
inconsistent response sequences. During data editing, the same
structures provide constraints for identifying records that are
incompatible with the prescribed relationships among variables.
Logical dependencies therefore constitute an essential component of
data quality assessment in official statistics
\citep{Fellegi1976,Concord2004,Pannekoek2005,FanGeerts2012}. 
The mathematical analysis of questionnaire routing has a long
tradition. Questionnaire structures can be represented naturally as
directed graphs in which vertices correspond to questions and edges
describe admissible transitions determined by previous responses
\citep{Fagan1988}. Graph theory consequently provides a suitable
framework for analysing skip patterns, structural missingness, and
the logical organization of questionnaires. Subsequent studies have
extended graph-based representations to questionnaire design,
validation, and data management \citep{Massoli2008}. 
This approach was subsequently implemented at ISTAT within SAGE, a
system for automatically generating edit rules from questionnaire
structures \citep{LoCastroMassoli2021}. 
Statistical data editing developed as a largely separate field of
methodological research. The Fellegi--Holt paradigm established the
theoretical basis for record-level consistency checking and
minimum-change correction based on systems of logical edit rules
\citep{Fellegi1976,deWaal2011}. This framework influenced the
development of data-editing systems used by National Statistical
Institutes, including ISTAT's CONCORD software and the methodological
work conducted within the EUREDIT project, as well as more recent
software environments for rule-based data editing
\citep{Concord2004,Pannekoek2005,deJonge2025,%
vanDerLooDeJonge2021}. 
Despite these developments, questionnaire modelling and statistical
data editing have remained only partially integrated. The former has
mainly addressed the representation and analysis of routing
structures, whereas the latter has focused on record validation and
automatic correction \citep{Bertossi2011,BohannonEtAl2005}. 
As far as can be ascertained from the existing literature, no formal
mathematical framework has been proposed for transforming a generic
routing structure into a canonical logical representation while
preserving its complete semantic content. 
Existing graph-based approaches do not
formally characterize the relationship between the routing graph and
the logical implication system derived from it. In this context, the
properties of semantic completeness, logical closure, and minimality
have also received limited formal treatment. 
This study addresses this gap by defining a canonical representation
of a generic routing structure. The construction is based on a
directed acyclic graph and an expanded incidence matrix that explicitly
encodes the modal transitions associated with each routing decision.
A system of Horn implications is then derived from this matrix
representation \citep{Horn1951,Lloyd1987,Miller2006}. The resulting
implication system provides a formal logical characterization of the
admissible configurations induced by the original routing structure
within the domain of structurally well-formed records, operating under
a closed-world assumption on variable applicability.
The main contribution is theoretical. The paper establishes that the
canonical representation preserves the semantics of the underlying
routing structure and examines the structural and operational minimality
of the resulting implication system. It also shows how logical consistency
can be characterized and computationally operationalized without explicitly
computing the full logical closure of the implication set, thereby avoiding
clause proliferation during record validation. These results connect graph
theory, Horn logic, and statistical data editing within a unified
mathematical framework. 
The framework supports the localization of routing and semantic
violations within an inconsistent record. The analysis identifies the
variables and logical constraints involved in each violation and
outlines how this diagnostic information can be formulated as the
input to a correction problem. However, it does not implement or
empirically evaluate an automatic correction procedure. The selection
of cells and replacement values, the specification of modification
costs, and the associated optimization strategy remain outside the
scope of the paper. 
The remainder of the paper is organized as follows.
Section~\ref{sec. theoretical_background} presents the theoretical
background. Section~\ref{sec:mathematical-framework} introduces the
mathematical framework, establishes its principal properties, develops
the localization of routing and semantic violations, and outlines how
the resulting diagnostic output can support a subsequent correction
model.
Section~\ref{sec:empirical-validation} provides the
empirical validation of the theoretical results. The final sections
discuss the implications of the framework for rule-based data editing
and present the main conclusions.

%%%%%%%%%%%%%%%%%%%%%%%%%%%%%%%%%%%%%%%%%%%%%%%%%%%%%%%%%%%%%%%%%%%%%%%%%%%%%%
%% SECTION 2: THEORETICAL BACKGROUND
%%%%%%%%%%%%%%%%%%%%%%%%%%%%%%%%%%%%%%%%%%%%%%%%%%%%%%%%%%%%%%%%%%%%%%%%%%%%%%

\section{Theoretical Background}
\label{sec. theoretical_background}

The concepts introduced in this section provide the theoretical
background required to introduce the proposed mathematical 
framework. 

\subsection{Directed Acyclic Graphs}

Directed graphs constitute one of the fundamental mathematical structures for
representing dependency systems. Their formal properties have been extensively
investigated in graph theory and provide the basis for modelling precedence,
causality, and information flow in a wide variety of applications 
\citep{Diestel2005}. 
This study considers finite graphs exclusively.
A graph is commonly denoted by $G=(V,E)$, where $V=\{v_1,\ldots,v_n\}$ 
is a finite set of vertices and $E\subseteq V\times V$ is the set of 
edges. 
A \textit{directed graph} is an ordered pair $G=(V,E)$ in which every edge
$(v_i,v_j)\in E$ represents an oriented connection from vertex $v_i$ to vertex
$v_j$. A \textit{directed path} of length $k$ is a sequence of vertices
\begin{equation}
(v_1,v_2,\ldots,v_{k+1}),
\end{equation}
such that $(v_i,v_{i+1})\in E$ for every $i=1,\ldots,k$. 
A \textit{directed cycle} is a directed path whose first and last vertices coincide,
whereas all intermediate vertices are pairwise distinct. 
A \textit{directed acyclic graph} (DAG) is a directed graph 
containing no directed cycles.
This property induces a partial order on the vertex set and guarantees that all
dependencies evolve in a single direction. 
A \textit{topological ordering} of a DAG is a permutation 
of its vertices
\begin{equation}
(v_{i_1},v_{i_2},\ldots,v_{i_n}),
\end{equation}
such that, for every edge $(v_a,v_b)\in E$, vertex $v_a$ precedes vertex
$v_b$ in the ordering. 
It is a classical result of graph theory that every finite directed acyclic
graph admits at least one topological ordering. A constructive proof follows
from the recursive removal of vertices having zero in-degree, a procedure that
preserves acyclicity until all vertices have been ordered. 
Topological orderings are generally not unique. Whenever two or more vertices
are not connected by directed paths, multiple valid orderings may exist.
Nevertheless, every admissible ordering preserves the partial order induced by
the graph.

\subsection{Incidence Matrix Representation}

The \textit{incidence matrix} represents one of the most fundamental algebraic
descriptions of a graph. Unlike the adjacency matrix, which directly encodes
connections between pairs of vertices, the incidence matrix describes the
relationship between vertices and edges and therefore preserves the local
topological structure of the graph. For this reason, incidence matrices play a
central role in algebraic graph theory, network analysis, and combinatorial
optimization. 
Consider a finite directed graph $G=(V,E)$ with $|V|=n$ vertices and
$|E|=m$ edges. The associated \textit{incidence matrix} is the matrix
\begin{equation}
B = (b_{ij}) \in \{-1, 0, +1\}^{n \times m},
\end{equation}
whose elements are defined by
\begin{equation}
b_{ij} =
\left\{
\begin{array}{rl}
+1, & \mbox{if edge } e_j \mbox{ leaves vertex } v_i,\\
-1, & \mbox{if edge } e_j \mbox{ enters vertex } v_i,\\
0,  & \mbox{otherwise.}
\end{array}
\right.
\end{equation}
Every column represents a directed edge of the graph and contains 
exactly one entry equal to $+1$ (the source), one entry equal
to $-1$ (the target), and all remaining entries equal to zero. As an immediate consequence,
the sum of the elements of each column is identically zero:
\begin{equation}
\sum_{i=1}^{n} b_{ij} = 0,
\qquad j=1,\ldots,m,
\end{equation}
reflecting the fact that every directed edge connects exactly one origin 
to one destination. 
Although the incidence matrix characterizes the local incidence relations of
a graph completely, it does not explicitly encode paths, reachability, or transitive 
dependencies, which require additional graph-theoretical constructions. 
The incidence representation extends naturally to directed
\textit{multigraphs}. Parallel edges are represented by distinct columns of
$B$, even when they share the same origin and destination.
Their multiplicity is therefore preserved, as well as the aforementioned 
basic properties of the incidence matrix. 

\subsection{Horn Logic}
\label{sec:horn_logic}

Horn logic constitutes an important branch of propositional 
logic, combining expressive power with efficient
deductive procedures. 
It is a standard formalism for knowledge representation, 
deductive databases, logic programming, and rule-based reasoning. 
A \textit{Horn clause} is a disjunction of literals containing at most one
positive literal. This restriction leads to remarkable computational
properties, making logical inference considerably more efficient than in
general propositional logic. Horn clauses are commonly written in implication
form as
\begin{equation}
a_1 \wedge a_2 \wedge \cdots \wedge a_k \rightarrow b,
\end{equation}
where $a_1,\ldots,a_k$ and $b$ denote propositional variables or ground atomic predicates representing variable--value assignments (e.g., $V_i = a$). 
In the implication
$a_1\land\cdots\land a_k\rightarrow b$, the propositions on the
left-hand side form the \textit{antecedent}, namely the conditions
that must hold, whereas the proposition on the right-hand side is the
\textit{consequent}, namely what must hold whenever those conditions
are satisfied. If the antecedent is empty ($k=0$), the consequent must hold
unconditionally and represents a \textit{fact} ($\top \rightarrow b$). If the
consequent is absent or represents absurdity ($\bot$), the conditions in the antecedent are forbidden from holding simultaneously, and the clause represents an
\textit{integrity constraint} or \textit{goal clause}:
\begin{equation}
a_1 \wedge a_2 \wedge \cdots \wedge a_k \rightarrow \bot.
\end{equation}
A \textit{Horn theory} is a finite collection of Horn clauses. Let
$\mathcal{H}$ denote a Horn theory and let $\varphi$ be a
propositional formula. The notation
\begin{equation}
\mathcal{H} \models \varphi
\end{equation}
means that $\varphi$ is logically implied by the clauses contained in
$\mathcal{H}$. More precisely, every truth interpretation satisfying all clauses in $\mathcal{H}$ must also satisfy $\varphi$. Thus,
the formula $\varphi$ represents a valid conclusion derived from the
theory. 
The consequences of a Horn theory are derived through
\textit{forward chaining}. This procedure repeatedly examines the
clauses in $\mathcal{H}$, starting from the propositions known to be
true. Each clause is evaluated iteratively, and its consequent is
derived whenever all the conditions in its antecedent are satisfied.
The procedure terminates when the iterative evaluation produces no
further consequent. 
If a Horn theory is satisfiable, this process determines its unique
least model, namely the smallest set of true propositions satisfying
all its clauses. If an integrity constraint is activated, the theory
is recognized as inconsistent with the given input assignment. This verification is performed efficiently without
examining all possible truth assignments, and its computational
complexity is linear in the size of the Horn theory. 
Logical implications are particularly suitable for representing
dependencies among categorical data variables: the antecedent specifies a combination
of observed values or structural applicability states, while the consequent specifies the required state or value assignment induced by that combination. Horn logic therefore provides a rigorous
and computationally efficient foundation for rule-based consistency
checking in statistical data editing and questionnaire validation.

\subsection{Rule-Based Data Editing}
\label{sec: rule_based_editing}

Rule-based data editing constitutes one of the classical approaches for
detecting and correcting inconsistencies in statistical and administrative
datasets. Its basic principle consists of expressing admissible relationships
among variables by means of logical rules that every valid record is expected
to satisfy. Whenever one or more rules are violated, the corresponding record
is regarded as potentially inconsistent and may require further investigation
or correction. 
The systematic use of logical edit rules has a long tradition in official
statistics, where large-scale surveys require automatic procedures capable of
identifying inconsistent responses while preserving as much information as
possible. Within this framework, logical consistency is interpreted as the
simultaneous satisfaction of all rules defining the admissible data space. 
An \textit{edit rule} is a logical implication or constraint describing a valid
relationship among one or more variables. A simple implication can be written
as
\begin{equation}
A \rightarrow B,
\end{equation}
where $A$ denotes the antecedent and $B$ the consequent, describing 
that condition $B$ must hold whenever condition
$A$ is satisfied. 
Logical consistency rules may involve several conditions,
\begin{equation}
A_{1}\wedge A_{2}\wedge\cdots\wedge A_{k}\rightarrow B,
\end{equation}
which naturally correspond to Horn clauses and therefore inherit the 
efficient deductive mechanisms discussed in the previous subsection. 
The complete collection of edit rules defines the logical consistency space of
the dataset. A record is considered admissible only if it satisfies every rule
belonging to the adopted rule set. Consequently, data editing can be viewed as
the verification of logical consistency with respect to a predefined knowledge
base. 
Standard statistical editing methodologies, including the Fellegi--Holt
framework, formulate the editing process as a constrained optimization problem.
Following the identification of inconsistent records, correction procedures seek a modified
version of each record that restores logical consistency while minimizing the
amount of information altered. 
Modern statistical editing systems extend these ideas by combining logical
rules with graph representations, optimization techniques, and automated
reasoning algorithms. These developments have considerably improved the
management of complex questionnaires and large administrative databases and
provide the conceptual background for the mathematical framework introduced in
the next section.

%%%%%%%%%%%%%%%%%%%%%%%%%%%%%%%%%%%%%%%%%%%%%%%%%%%%%%%%%%%%%%%%%%%%%%%%%%%%%%
%% SECTION 3: MATHEMATICAL FRAMEWORK
%%%%%%%%%%%%%%%%%%%%%%%%%%%%%%%%%%%%%%%%%%%%%%%%%%%%%%%%%%%%%%%%%%%%%%%%%%%%%%

\section{Mathematical Framework}
\label{sec:mathematical-framework}
	
This section develops the theoretical foundations of the proposed
framework. The construction starts from a canonical directed acyclic
graph (DAG) representing the logical dependency structure of the
data. In practical applications, this graph is rarely available
directly in mathematical form. Structured datasets, particularly
those produced by statistical questionnaires, are commonly governed
by deterministic logical dependencies among variables. Comparable
structures also occur in administrative registers, integrated
statistical databases, and information systems, where the underlying
dependencies may be obscured by implementation-specific constructs. 
In order to apply this framework, the original
dependency structure must therefore be transformed into an equivalent
canonical representation. This normalization step resolves compound
routing constructs, including OR groups, XOR groups, derived
variables, and other implementation-specific structures. Auxiliary
variables are introduced whenever necessary to preserve the logical
semantics and the acyclic structure. The output of the normalization
is a canonical DAG suitable for formal analysis. 
The proposed formulation leverages research work 
originally developed for questionnaire routing \citep{Massoli2008}. 
The mathematical objects described in this section 
are derived exclusively from the resulting DAG created by 
adopting the aforementioned methodology.

\subsection{Canonical Representation of the Routing Structure}
\label{subsec:canonical-routing}

The process of normalizing data for editing requires that all 
values for each variable fall within their predefined domain 
(with numerical variables transformed into categorical ones), 
so that any value outside its domain is treated as null. 
DAG nodes associated with a set of variables (e.g., logical OR 
or XOR groups) must be aggregated, and auxiliary variables (i.e., 
those not directly observed) are inserted into the record to 
correctly construct the DAG structure. In a more general context,
the same graph can represent logical dependencies that define 
permissible record configurations.  
Let $G=(V,E)$ be a directed acyclic graph, where $V=\{V_1,\ldots,V_n\}$ 
is the ordered set of variables and $E\subseteq V\times V$ is the set 
of feasible routing transitions. Each variable $V_i$ has
a finite categorical domain $D_i=\{1,\ldots,k_i\}$, with $k_i\geq 2$. 
The modalities of each domain are mutually exclusive and exhaustive,
so exactly one modality is observed whenever $V_i$ is active. 
In this study, the term \textit{modal} means
\textit{modality-specific}: it refers exclusively to the categorical
modalities assumed by the variables and not to modal logic. 
The vertices of the graph are displayed in a pre-fixed topological 
ordering $(V_1,\ldots,V_n)$ such that
\begin{equation}
(V_i,V_j)\in E
\quad\Longrightarrow\quad
i<j.
\end{equation}
This ordering must coincide with the logical execution order 
of the normalized dependency structure. 
Considering survey questionnaires, routing decisions generally depend
on the modalities assumed by the variables:
\begin{equation}
\tau:
\bigcup_{i=1}^{n}
\left(\{V_i\}\times D_i\right)
\longrightarrow
V\cup\{\mathrm{END}\},
\label{eq:transition-function}
\end{equation}
where $\tau(V_i,a)$ is the next active variable reached after
observing modality $a\in D_i$. The symbol $\mathrm{END}$ denotes the
distinguished terminal state and does not belong to $V$.
It represents a routing decision which activates no subsequent
variable and allows terminal modal transitions to be retained in the
canonical representation.

\begin{definition}[Modal routing transition]
\label{def:modal-routing-transition}
Let $V_i$ be a variable with finite domain $D_i$, and let
$a\in D_i$. A modal routing transition is the routing decision
uniquely determined by observing modality $a$ of $V_i$. It is
characterized by the destination $\tau(V_i,a)$ and by the set
$S(V_i,a)$ of variables that become structurally inactive as a
consequence of that routing decision.
\end{definition}

The destination may be another variable in $V$ or the terminal state
$\mathrm{END}$. In the latter case, the transition terminates the
routing path.

\begin{definition}[Complete routing transition]
\label{def:complete-routing-transition}
For every pair $(V_i,a)$, the complete routing transition is
\begin{equation}
T(V_i,a)
=
\bigl(
\tau(V_i,a),
S(V_i,a)
\bigr),
\label{eq:complete-routing-transition}
\end{equation}
where $S(V_i,a)$ is the complete set of variables rendered
structurally inactive by the routing decision determined by
$(V_i,a)$.
\end{definition}
The complete routing specification is represented by the indexed
family
\begin{equation}
\mathcal{T}
=
\left\{
T(V_i,a):
V_i\in V,\;
a\in D_i
\right\}.
\label{eq:complete-transition-family}
\end{equation}

\begin{proposition}
\label{prop:routing-path-determination}
The family $\mathcal{T}$ uniquely determines the set of admissible
routing paths. Given the root variable and the modality observed at
each active variable, it determines exactly one admissible path.
\end{proposition}

\begin{proof}
For every active variable $V_i$ and every observed modality
$a\in D_i$, the transition function specifies one destination
$\tau(V_i,a)$ and one set $S(V_i,a)$ of structurally inactive
variables. Hence, the next routing state is uniquely determined.
Starting from the root and iterating the selected complete
transitions produces a unique sequence of active variables. Since
$G$ is acyclic, no variable is visited more than once, and the
iteration terminates after finitely many steps at $\mathrm{END}$.
Thus, every admissible sequence of observed modalities generates
exactly one admissible routing path, and the family $\mathcal{T}$
determines the complete set of such paths.
\end{proof}
The preceding result shows that routing is determined by complete
modal transitions rather than by graph adjacency alone. A canonical
representation must therefore preserve, for every pair $(V_i,a)$,
the destination and the complete set of variables made inactive by
the corresponding decision.

\begin{definition}[Expanded incidence matrix (transposed)]
\label{def:expanded-incidence-matrix}
Let $\mathcal{T}$ be the indexed family of complete routing
transitions. 
The expanded incidence matrix (transposed), denoted by
$\mathbf B^T$, is obtained by expanding the routing specification
over all modalities of every originating variable.
The transposed form is adopted so that each modal routing transition
is represented by a separate row, thereby supporting its direct
association with the corresponding block of Horn implications. 
The rows of $\mathbf B^T$ form the indexed family
\begin{equation}
\left|\operatorname{Rows}(\mathbf B^T)\right|
=
\left\{
r_{i,a}:
V_i\in V,\;
a\in D_i
\right\},
\label{eq:rows-expanded-matrix}
\end{equation}
where
\begin{equation}
r_{i,a}
=
\bigl(
V_i,
a,
\tau(V_i,a),
S(V_i,a)
\bigr).
\label{eq:canonical-modal-row}
\end{equation}
Each row is identified by the originating variable and its
activating modality. Consequently, two rows remain distinct modal
transitions even when their numerical incidence patterns coincide.
\end{definition}
The matrix $\mathbf B^T$ is called the canonical routing
representation. 
Here and throughout the paper, canonicity is understood relative to
the fixed normalized routing specification: once its variables,
domains, complete modal transitions, and topological indexing have
been fixed, the construction determines a unique representation.
It preserves every complete modal transition and is
the sole routing object from which the logical constructions
developed in the following subsections are derived. 
The relationship between the routing specification and its canonical
matrix representation is formalized by the following theorem.

\begin{theorem}[Routing isomorphism]
\label{thm:routing-isomorphism}
Let $\mathcal{T}$ be the indexed family of complete routing
transitions induced by $G$, and let $\mathbf B^T$ be the
corresponding expanded incidence matrix. Then the mapping
\begin{equation}
\Phi:
\mathcal{T}
\longrightarrow
\operatorname{Rows}(\mathbf B^T),
\qquad
\Phi\bigl(T(V_i,a)\bigr)=r_{i,a},
\label{eq:routing-isomorphism}
\end{equation}
is a bijection. Moreover, it preserves the complete routing
semantics:
\begin{equation}
T(V_i,a)
=
\bigl(
\tau(V_i,a),
S(V_i,a)
\bigr)
\quad\Longleftrightarrow\quad
r_{i,a}
=
\bigl(
V_i,
a,
\tau(V_i,a),
S(V_i,a)
\bigr).
\label{eq:routing-semantics-preservation}
\end{equation}
\end{theorem}

\begin{proof}
For every indexed transition $T(V_i,a)\in\mathcal{T}$, the
construction of $\mathbf B^T$ produces exactly one row $r_{i,a}$
containing the same destination and inactive-variable set. Hence,
$\Phi$ is well defined. 
If two transitions have different indices $(V_i,a)$, their rows have
different modal identifiers. Therefore, $\Phi$ is injective. Every
row of $\mathbf B^T$ is generated from one indexed transition in
$\mathcal{T}$, so $\Phi$ is also surjective. The displayed
equivalence follows directly from the definition of $r_{i,a}$.
Thus, $\Phi$ is a semantics-preserving bijection.
\end{proof}
Consequently, $\mathbf B^T$ is an isomorphic representation of the
complete routing specification. Its row identifiers preserve the
identity of the modal transitions, while its entries preserve their
destinations and structural-inactivity information.

\subsection{Horn Theory Induced by the Routing Structure}
\label{subsec:horn-theory}

The canonical routing representation is now translated into a Horn
theory. Each row
$r\in\operatorname{Rows}(\mathbf B^T)$ identifies one modal routing
transition and contains its activating modality, destination, and
complete set of structurally inactive variables. Hence, each row
determines one compound routing implication.

\begin{definition}[Compound routing implication]
\label{def:compound-routing-implication}
Let
\begin{equation}
r=r_{i,a}
=
\bigl(V_i,a,\tau(V_i,a),S(V_i,a)\bigr)
\in\operatorname{Rows}(\mathbf B^T).
\end{equation}
The compound routing implication associated with $r$ is
\begin{equation}
\varphi_r:
\quad
V_i=a \Longrightarrow \Psi_r,
\label{eq:compound-routing-implication}
\end{equation}
where, writing $S_r=S(V_i,a)$,
\begin{equation}
\Psi_r=
\begin{cases}
V_j\displaystyle\wedge
\bigwedge_{V_k\in S_r}\neg V_k,
& \text{if }\tau(V_i,a)=V_j\in V,\\[12pt]
\displaystyle\bigwedge_{V_k\in S_r}\neg V_k,
& \text{if }\tau(V_i,a)=\mathrm{END}.
\end{cases}
\label{eq:compound-routing-consequent}
\end{equation}
Here, $V_j$ means that the destination variable is active, whereas
$\neg V_k$ means that $V_k$ is structurally inactive. The empty
conjunction is understood as $\top$.
\end{definition}
The second case in Equation~\eqref{eq:compound-routing-consequent} 
treats a terminal transition without introducing $\mathrm{END}$ as a data variable.
The consequent of $\varphi_r$ may contain several literals and is
therefore decomposed into atomic Horn implications.

\begin{definition}[Atomic expansion]
\label{def:atomic-expansion}
For a row $r=r_{i,a}$, define the destination block
\begin{equation}
\mathcal{D}(r)=
\begin{cases}
\{V_i=a\Longrightarrow V_j\},
& \text{if }\tau(V_i,a)=V_j\in V,\\
\varnothing,
& \text{if }\tau(V_i,a)=\mathrm{END},
\end{cases}
\label{eq:destination-block}
\end{equation}
and the structural-inactivity block
\begin{equation}
\mathcal{S}(r)
=
\left\{
V_i=a\Longrightarrow\neg V_k:
V_k\in S_r
\right\}.
\label{eq:inactivity-block}
\end{equation}
The atomic expansion generated by $r$ is
\begin{equation}
\mathcal{R}(r)
=
\mathcal{D}(r)\cup\mathcal{S}(r).
\label{eq:atomic-expansion}
\end{equation}
\end{definition}
Every member of $\mathcal{R}(r)$ is a Horn clause. Moreover, the
compound implication and its atomic expansion are logically
equivalent:
\begin{equation}
\varphi_r
\equiv
\bigwedge_{h\in\mathcal{R}(r)}h.
\label{eq:compound-atomic-equivalence}
\end{equation}
Thus, one row generates one compound implication and one finite,
possibly empty, indexed block of atomic Horn implications. A block
is empty only when the transition reaches $\mathrm{END}$ and renders
no variable structurally inactive; in that case its compound
consequent is $\top$.

\begin{definition}[Routing Horn theory]
\label{def:routing-horn-theory}
The routing Horn theory induced by the canonical routing
representation is
\begin{equation}
\mathcal{H}
=
\bigcup_{r\in\operatorname{Rows}(\mathbf B^T)}
\mathcal{R}(r).
\label{eq:routing-horn-theory}
\end{equation}
\end{definition}
The correspondence is therefore between matrix rows and indexed
atomic blocks, not between matrix rows and individual clauses of $\mathcal{H}$.

\begin{proposition}[Row-to-block correspondence]
\label{prop:row-to-block-correspondence}
The assignment
\begin{equation}
r\longmapsto\mathcal{R}(r)
\label{eq:row-to-block-correspondence}
\end{equation}
establishes a bijection between
$\operatorname{Rows}(\mathbf B^T)$ and the indexed family
\begin{equation}
\mathfrak{R}(\mathbf B^T)
=
\bigl(
\mathcal{R}(r)
\bigr)_{r\in\operatorname{Rows}(\mathbf B^T)}.
\label{eq:indexed-block-family}
\end{equation}
\end{proposition}

\begin{proof}
Each row $r$ uniquely specifies the origin, activating modality,
destination, and complete structural-inactivity set. It therefore
uniquely determines $\mathcal{R}(r)$. Conversely, every member of the
indexed family is generated from, and retains the index of, exactly
one row. Thus, distinct modal transitions remain distinguishable even
if their unindexed atomic expansions coincide. The assignment is
therefore one-to-one and onto at the level of indexed blocks.
\end{proof}

Atomization explains why the number of rows and the number of atomic
rules need not agree. In general,
\begin{equation}
\left|
\operatorname{Rows}(\mathbf B^T)
\right|
\neq
\left|\mathcal{H}\right|,
\label{eq:rows-atomic-cardinality}
\end{equation}
due to the fact that one row may generate a destination rule together with one
rule for each variable rendered structurally inactive. Conversely, a
terminal row may generate no destination rule.

\begin{definition}[Canonical Horn generator]
\label{def:canonical-horn-generator}
The canonical Horn generator is the mapping
\begin{equation}
\Gamma:
\operatorname{Rows}(\mathbf B^T)
\longrightarrow
\mathfrak{R}(\mathbf B^T),
\qquad
\Gamma(r)=\mathcal{R}(r),
\label{eq:canonical-horn-generator}
\end{equation}
where the codomain is the indexed family defined in
Equation~\eqref{eq:indexed-block-family}.
\end{definition}
The generator uses only the information contained in the canonical
routing representation. The theory $\mathcal{H}$ is obtained by
taking the union of the blocks generated by $\Gamma$.

\begin{lemma}
\label{lem:deterministic-horn-generator}
The canonical Horn generator $\Gamma$ is deterministic.
\end{lemma}

\begin{proof}
Each row uniquely specifies the activating modal event, destination,
and complete structural-inactivity set. Equations
\eqref{eq:destination-block}--\eqref{eq:atomic-expansion} therefore
determine exactly one indexed atomic block. No alternative block can
be generated from the same row.
\end{proof}
\begin{theorem}[Canonical Horn representation]
\label{thm:canonical-horn-representation}
Let $G$ be a routing DAG equipped with the domains $D_i$ and the
transition function $\tau$, and let $\mathbf B^T$ be its canonical
routing representation. Then the indexed block family
$\mathfrak{R}(\mathbf B^T)$ and the atomic routing Horn theory
$\mathcal{H}$ are uniquely determined by the routing specification.
\end{theorem}

\begin{proof}
By Theorem~\ref{thm:routing-isomorphism}, the complete modal routing
transitions are in bijection with
$\operatorname{Rows}(\mathbf B^T)$. By
Lemma~\ref{lem:deterministic-horn-generator}, each row uniquely
determines its indexed block $\mathcal{R}(r)$. Hence both
$\mathfrak{R}(\mathbf B^T) = \bigl(\mathcal{R}(r)\bigr)_{r\in\operatorname{Rows}(\mathbf B^T)}$
and
$\mathcal{H} = \bigcup_{r\in\operatorname{Rows}(\mathbf B^T)} \mathcal{R}(r)$
are uniquely determined. Therefore, no alternative atomic routing
Horn theory can be generated by the canonical construction from the
same routing specification.
\end{proof}
The theorem makes explicit that $\mathcal{H}$ is not an independent
collection of editing rules specified externally. It is the logical
image of the canonical routing representation. The row-to-block
correspondence is preserved, while atomization provides the clause
level required for logical inference and consistency verification.

\begin{definition}[Structurally consistent record]
\label{def:structurally-consistent-record}
Let $x$ be a data record encoded according to the modal
representation adopted in this paper. The record is structurally
consistent with respect to $\mathcal{H}$ if
\begin{equation}
x\models\mathcal{H}.
\label{eq:structurally-consistent-record}
\end{equation}
\end{definition}

Once $\mathcal{H}$ has been generated, structural consistency can be
verified without direct access to the original routing graph.

\begin{lemma}
\label{lem:admissible-path-structural-consistency}
Every admissible path generated by the routing specification produces
a structurally consistent record.
\end{lemma}

\begin{proof}
Consider an admissible path starting at the root. At each visited
variable, exactly one modality activates one row $r$ of
$\mathbf B^T$. If the transition reaches a variable $V_j$, that
variable is active; every variable in $S_r$ is structurally inactive.
The record therefore satisfies every implication in
$\mathcal{R}(r)$. For a terminal transition, only the implications
associated with $S_r$ must be satisfied. 
Every row associated with a nonactivated modality has a false
antecedent and is satisfied vacuously. Hence the record satisfies all
atomic implications in $\mathcal{H}$, so it is structurally
consistent.
\end{proof}
This lemma establishes the first direction of the relationship
between routing and logical semantics. The converse requires complete
and well-formed modal records and is established in the following
subsection.

\begin{proposition}[Implementation independence]
\label{prop:implementation-independence}
The atomic routing Horn theory $\mathcal{H}$ is independent of the
physical implementation of the routing structure.
\end{proposition}

\begin{proof}
The construction depends exclusively on the complete modal
transitions encoded by $\mathbf B^T$. Any implementation yielding the
same canonical representation yields the same indexed blocks and,
therefore, the same theory $\mathcal{H}$.
\end{proof}

\begin{theorem}[Semantic preservation]
\label{thm:semantic-preservation}
Let $G$ be a routing DAG equipped with its domains and transition
function. Every modal routing transition is represented by exactly
one indexed atomic block in $\mathfrak{R}(\mathbf B^T)$, and every
indexed atomic block is generated by exactly one modal routing
transition.
\end{theorem}

\begin{proof}
Theorem~\ref{thm:routing-isomorphism} assigns every modal routing
transition to exactly one row $r$ of $\mathbf B^T$. By
Proposition~\ref{prop:row-to-block-correspondence}, $r$ determines
exactly one indexed block $\Gamma(r)=\mathcal{R}(r)$. This block is
the complete atomic expansion of the corresponding compound
implication and therefore preserves its destination, when present,
and its complete structural-inactivity set. 
Conversely, every indexed block in
$\mathfrak{R}(\mathbf B^T)$ retains the index of one row, and every
row represents one modal routing transition. The resulting
correspondence is therefore one-to-one and onto.
\end{proof}
The theorem concerns indexed blocks rather than individual atomic
implications. One transition may generate several atomic rules,
which is precisely the distinction expressed by
Equation~\eqref{eq:rows-atomic-cardinality}.

\begin{corollary}
\label{cor:canonical-logical-representation}
The indexed family $\mathfrak{R}(\mathbf B^T)$ is a canonical logical
representation of the complete modal routing transitions, and
$\mathcal{H}$ is its associated atomic Horn theory.
\end{corollary}

\begin{proof}
The result follows from the routing isomorphism, the determinism of
$\Gamma$, and the bijection established in
Theorem~\ref{thm:semantic-preservation}.
\end{proof}
The exact relationship between admissible routing configurations and
the complete, well-formed modal models of $\mathcal{H}$ is established
in the following subsection.

\subsection{Routing Admissibility and Logical Completeness}
\label{subsec:routing-admissibility}

This subsection establishes the exact relationship between the
configurations generated by the routing specification and the models
of the pertaining atomic Horn theory. The modal information must be
retained explicitly because routing decisions depend on the values
assumed by active variables.

\begin{definition}[Admissible modal routing path]
\label{def:admissible-modal-routing-path}
Let $V_{i_1}$ be the root of $G$. An admissible modal routing path is
a finite sequence
\begin{equation}
P=
\bigl(
(V_{i_1},a_1),
\ldots,
(V_{i_m},a_m),
\mathrm{END}
\bigr),
\label{eq:admissible-modal-routing-path}
\end{equation}
where $a_\ell\in D_{i_\ell}$ and
\begin{equation}
\tau(V_{i_\ell},a_\ell)=V_{i_{\ell+1}},
\qquad
\ell=1,\ldots,m-1,
\label{eq:path-successor-condition}
\end{equation}
while
\begin{equation}
\tau(V_{i_m},a_m)=\mathrm{END}.
\label{eq:path-terminal-condition}
\end{equation}
\end{definition}
The topological ordering of $G$ ensures that no variable occurs more
than once in $P$ and that every admissible path is finite.

\begin{definition}[Configuration generated by a path]
\label{def:path-configuration}
The complete modal record generated by an admissible path $P$ is the
configuration $x(P)$ defined, for every $V_i\in V$, by
\begin{equation}
x_i(P)=
\begin{cases}
a_\ell,
& \text{if }V_i=V_{i_\ell}\text{ for some }\ell,\\
\mathrm{NULL},
& \text{if }V_i\text{ is not visited by }P.
\end{cases}
\label{eq:path-configuration}
\end{equation}
The set of admissible routing configurations is
\begin{equation}
\mathcal{A}_G
=
\left\{
x(P):
P\text{ is an admissible modal routing path}
\right\}.
\label{eq:admissible-configuration-set}
\end{equation}
\end{definition}

\begin{proposition}[Path--configuration uniqueness]
\label{prop:path-configuration-uniqueness}
Every admissible modal routing path generates exactly one element of
$\mathcal{A}_G$. Conversely, every element of $\mathcal{A}_G$
retains the complete ordered sequence of modal events which 
generated it.
\end{proposition}
\begin{proof}
For each visited variable, $P$ records its unique observed modality;
every unvisited variable is assigned $\mathrm{NULL}$. Thus,
Equation~\eqref{eq:path-configuration} determines exactly one 
record. 
Conversely, the root is active in $x(P)$ and its recorded modality
determines a unique successor through $\tau$. Repeating this argument
reconstructs every subsequent modal event until $\mathrm{END}$ is
reached. The reconstruction is finite because $G$ is acyclic. 
The generating modal sequence is uniquely recovered.
\end{proof}
To formulate the converse of soundness, arbitrary propositional
interpretations must be distinguished from complete records that
respect the modal encoding and contain no unsupported active
variables.

\begin{definition}[Well-formed modal record]
\label{def:well-formed-modal-record}
Let $V_\rho$ denote the root of $G$. A complete modal record $x$ is
well formed with respect to $G$ if the following conditions hold: 
The root $V_\rho$ is active. Every active variable $V_i$ assumes
exactly one modality $a\in D_i$, and every inactive variable assumes
$\mathrm{NULL}$. Moreover, every active nonroot variable $V_j$ has
exactly one active modal predecessor: there exists exactly one active
pair $(V_i,a)$ such that
\begin{equation}
\tau(V_i,a)=V_j.
\label{eq:active-predecessor-condition}
\end{equation}
The set of all records satisfying these requirements is denoted by
$\mathcal{X}_G$.
\end{definition}
The predecessor condition excludes disconnected or additionally
activated variables that could otherwise satisfy the Horn theory
without belonging to the path selected from the root.

\begin{definition}[Routing-relative model set]
\label{def:routing-relative-model-set}
The model set of $\mathcal{H}$ relative to the complete modal-record
semantics is
\begin{equation}
\operatorname{Mod}_G(\mathcal{H})
=
\operatorname{Mod}(\mathcal{H})
\cap
\mathcal{X}_G.
\label{eq:modal-model-set}
\end{equation}
\end{definition}

\begin{theorem}[Soundness]
\label{thm:soundness}
Let $G$ be a normalized deterministic routing DAG, let
$\mathbf B^T$ be its canonical routing representation, and let
$\mathcal{H}$ be the associated atomic routing Horn theory. Then
every admissible routing configuration is a routing-relative model
of $\mathcal{H}$:
\begin{equation}
\mathcal{A}_G
\subseteq
\operatorname{Mod}_G(\mathcal{H}).
\label{eq:restricted-soundness}
\end{equation}
\end{theorem}

\begin{proof}
Let $x\in\mathcal{A}_G$. By definition, there exists an admissible
modal routing path $P$ such that $x=x(P)$. Every modal event
$(V_i,a)$ in $P$ identifies one row
$r_{i,a}\in\operatorname{Rows}(\mathbf B^T)$. 
If $\tau(V_i,a)=V_j\in V$, the path visits $V_j$ immediately after
$V_i$. Moreover, every variable in $S(V_i,a)$ is absent from the path
and is therefore assigned $\mathrm{NULL}$. Hence $x$ satisfies the
destination implication and all structural-inactivity implications
in $\mathcal{R}(r_{i,a})$. If the transition reaches
$\mathrm{END}$, the same argument applies to the structural-inactivity implications, while no destination implication is
generated. 
For every modal event not selected by $P$, the antecedent is false,
so its implications are satisfied vacuously. Consequently, $x\models\mathcal{H}$.
The construction of $x(P)$ assigns one modality to each visited
variable and $\mathrm{NULL}$ to every other variable. Each visited
nonroot variable has the unique preceding modal event in $P$ as its
active predecessor. Thus, $x\in\mathcal{X}_G$, and therefore
$x\in\operatorname{Mod}_G(\mathcal{H})$.
This proves the stated inclusion.
\end{proof}

\begin{corollary}
\label{cor:soundness}
No configuration generated by an admissible modal routing path can
be classified as logically inconsistent by $\mathcal{H}$.
\end{corollary}
Soundness proves that the canonical construction introduces no false
violations. The reverse inclusion establishes that, within the
well-formed modal-record semantics, the theory introduces no
spurious admissible configurations.

\begin{theorem}[Logical completeness]
\label{thm:logical-completeness}
Under the assumptions of Theorem~\ref{thm:soundness}, every
routing-relative model of $\mathcal{H}$ is generated by an admissible
modal routing path of $G$. Hence,
\begin{equation}
\operatorname{Mod}_G(\mathcal{H})
\subseteq
\mathcal{A}_G.
\label{eq:logical-completeness}
\end{equation}
\end{theorem}

\begin{proof}
Let $x\in\operatorname{Mod}_G(\mathcal{H})$. Since
$x\in\mathcal{X}_G$, the root $V_{i_1}$ is active and assumes a
unique modality $a_1\in D_{i_1}$. The pair $(V_{i_1},a_1)$
identifies one row $r_{i_1,a_1}$ and one complete transition
$T(V_{i_1},a_1) = \bigl(\tau(V_{i_1},a_1), S(V_{i_1},a_1)\bigr)$. 
Suppose first that $\tau(V_{i_1},a_1)=V_{i_2}\in V$. Because
$x\models\mathcal{H}$ and the antecedent $V_{i_1}=a_1$ is true, the
destination implication in $\mathcal{R}(r_{i_1,a_1})$ requires
$V_{i_2}$ to be active. Every variable in $S(V_{i_1},a_1)$ is
required to be inactive. The unique modality $a_2$ recorded for
$V_{i_2}$ then identifies the next complete transition. 
Iterating this argument yields a sequence of active modal events
$(V_{i_1},a_1), (V_{i_2},a_2), \ldots$.
At every step, $\tau$ uniquely determines the successor. Since all
successors occur later in the topological ordering, the sequence is
finite and its final selected transition reaches $\mathrm{END}$.
It therefore defines an admissible modal routing path $P$.  
It remains to show that $P$ generates the whole record $x$, rather
than only part of it. Every variable visited by $P$ has, by
construction, the same modality in $P$ and in $x$. Assume that an
additional variable were active in $x$ but absent from $P$. By
well-formedness, it would have an active modal predecessor. Repeating
the predecessor relation backwards must reach the root because the
graph is finite and acyclic. This would produce a second selected
successor from some active modal event, contradicting the fact that
$\tau$ is a function. Hence no additional active variable exists. 
All remaining variables are inactive in $x$ and receive
$\mathrm{NULL}$ in $x(P)$. Therefore $x=x(P)$, so
$x\in\mathcal{A}_G$. This proves the reverse inclusion.
\end{proof}

\begin{corollary}[Exact logical characterization]
\label{cor:exact-logical-characterization}
Under the assumptions of the soundness and logical completeness
theorems,
\begin{equation}
\mathcal{A}_G=\operatorname{Mod}_G(\mathcal{H}).
\label{eq:exact-logical-characterization}
\end{equation}
\end{corollary}

\begin{proof}

Theorem~\ref{thm:soundness} establishes $\mathcal{A}_G \subseteq \operatorname{Mod}_G(\mathcal{H})$, whereas Theorem~\ref{thm:logical-completeness} establishes $\operatorname{Mod}_G(\mathcal{H}) \subseteq \mathcal{A}_G$. Therefore, the two sets coincide.
\end{proof}

\begin{corollary}[Converse of soundness]
\label{cor:converse-soundness}
For every complete and well-formed modal record $x\in\mathcal{X}_G$,
\begin{equation}
x\models\mathcal{H}
\quad\Longrightarrow\quad
x\in\mathcal{A}_G.
\label{eq:converse-soundness}
\end{equation}
\end{corollary}

\begin{proof}
If $x\in\mathcal{X}_G$ and $x\models\mathcal{H}$, then
$x\in\operatorname{Mod}_G(\mathcal{H})$ by
Definition~\ref{def:routing-relative-model-set}. The conclusion
follows from Theorem~\ref{thm:logical-completeness}.
\end{proof}
The converse is deliberately stated relative to $\mathcal{X}_G$.
Without modal well-formedness, an arbitrary propositional
interpretation could satisfy $\mathcal{H}$ merely because all modal
antecedents are false, without representing a data record generated
by the routing structure. 
The equality in
Equation~\eqref{eq:exact-logical-characterization} is the central
semantic result: the canonical atomic Horn theory is sound and
complete for the admissible configurations of the normalized
deterministic routing structure. Accordingly, satisfaction of
$\mathcal{H}$ provides an exact logical criterion for routing
admissibility within the complete modal-record domain.

\subsection{Embedding Semantic Edits into the Canonical Framework}
\label{subsec:semantic-embedding}

The canonical routing theory introduced earlier in this paper 
characterizes precisely the logical constraints induced by the 
routing structure. Data validation may also require semantic 
modifications that cannot be derived from routing transitions; 
such modifications express logical or arithmetic relationships 
between observed variables and must therefore be provided as 
an additional component of the data specification. 
The proposed framework therefore incorporates each semantic edit by means of an
auxiliary categorical variable inserted in the DAG structure as being a node. This stores the deterministic result
of the corresponding predicate, while an explicitly specified set of
accepted outcomes determines whether that result is semantically
valid. This distinction is essential: representing the result of a
predicate does not impose its validity.

\begin{definition}[Semantic predicate]
\label{def:semantic-predicate}

Let $I_q\subseteq\{1,\ldots,n\}$ be the indices of the variables
required by edit $q$. A semantic predicate is a deterministic map
\begin{equation}
\phi^{(q)}:
\prod_{i\in I_q}
\bigl(D_i\cup\{\mathrm{NULL}\}\bigr)
\longrightarrow
\{1,2,\mathrm{NULL}\},
\label{eq:semantic-predicate}
\end{equation}
where each semantic edit is interpreted as a conditional requirement:
an activation condition determines whether the edit applies, while
the required condition specifies the values that must hold whenever
the edit is active. Accordingly,
\begin{equation}
\phi^{(q)}=
\begin{cases}
1,
& \text{if the edit is active and its required condition}
\\[-2pt]
& \text{is satisfied},\\
2,
& \text{if the edit is not active or cannot be evaluated}
\\[-2pt]
& \text{because one or more required inputs are}
\\[-2pt]
& \text{unobserved},\\
\mathrm{NULL},
& \text{if the edit is active and evaluable but its}
\\[-2pt]
& \text{required condition is violated}.
\end{cases}
\label{eq:semantic-predicate-codification}
\end{equation}
\end{definition}
\noindent
No restriction is imposed on the internal form of
$\phi^{(q)}$. 

\begin{definition}[Accepted semantic outcomes]
\label{def:accepted-semantic-outcomes}

For every predicate $\phi^{(q)}$, let
\begin{equation}
A_q\subseteq\{1,2\}
\label{eq:accepted-semantic-outcomes}
\end{equation}
\noindent
denote its nonempty set of accepted outcomes. For the conditional
validity edits considered here,
\begin{equation}
A_q=\{1,2\}.
\label{eq:conditional-edit-accepted-outcomes}
\end{equation}
Outcome $1$ denotes an applicable and satisfied edit, whereas outcome
$2$ denotes a legitimately inactive or non-evaluable edit. These two
accepted outcomes are distinct semantic evaluations that lead to the
same consistency decision. 
The value $\mathrm{NULL}$ lies outside $A_q$ and identifies an active
and evaluable edit whose required condition is violated.
\end{definition}

\begin{definition}[Auxiliary semantic-edit node]
For every semantic predicate $\phi^{(q)}$, introduce an auxiliary
categorical variable $E^{(q)}$ whose value is determined by
\[
E^{(q)}=\phi^{(q)}\bigl((V_i)_{i\in I_q}\bigr),
\]
with evaluation domain
$D_{\mathrm{eval}}(E^{(q)})=\{1,2,\mathrm{NULL}\}$ and admissible
domain $D_{\mathrm{adm}}(E^{(q)})=A_q\subseteq\{1,2\}$.
The node is semantically valid if and only if $E^{(q)}\in A_q$.
\end{definition}
\noindent
The auxiliary node is not directly observed but is evaluated as a
deterministic function of the variables participating in the edit.
Its evaluation domain must therefore be distinguished from its
admissible domain. For the conditional edits considered here,
$E^{(q)}=1$ and $E^{(q)}=2$ are both admissible outcomes. The former
denotes an applicable and satisfied edit, whereas the latter denotes
an edit that is legitimately inactive or non-evaluable under the
routing structure. By contrast, $\mathrm{NULL}$ belongs to the
evaluation domain but not to the admissible domain and identifies an
active and evaluable semantic edit whose required condition is
violated. 

\begin{definition}[Augmented modal record]
\label{def:augmented-modal-record}

For a modal record $x\in\mathcal{X}_G$, its semantic augmentation is
\begin{equation}
x^+
=
\bigl(
x,
e^{(1)}(x),
\ldots,
e^{(m)}(x)
\bigr),
\label{eq:augmented-modal-record}
\end{equation}
where
\begin{equation}
e^{(q)}(x)
=
\phi^{(q)}
\bigl((x_i)_{i\in I_q}\bigr).
\label{eq:semantic-augmentation-map}
\end{equation}
\noindent
Let $\mathcal{X}_G^+$ denote the set of all such deterministic
augmentations of records in $\mathcal{X}_G$.
\end{definition}
\noindent
Requiring $x^+\in\mathcal{X}_G^+$ prevents the auxiliary values from
being assigned independently of the predicates that define them.
This is the semantic counterpart of modal well-formedness in
Subsection~\ref{subsec:routing-admissibility}.

\begin{definition}[Extended dependency DAG]
\label{def:extended-dependency-dag} 
Let
\begin{equation}
\mathcal{E}
=
\{E^{(1)},\ldots,E^{(m)}\}
\end{equation}
be the set of auxiliary semantic-edit nodes. The extended dependency
DAG is
\begin{equation}
G^+=(V^+,E^+),
\qquad
V^+=V\cup\mathcal{E},
\label{eq:extended-dependency-dag}
\end{equation}
where $E^+$ contains the routing edges of $G$ and, for every
$i\in I_q$, a semantic-dependency edge from $V_i$ to $E^{(q)}$.
Each node $E^{(q)}$ is placed after all variables in $I_q$ in an
extended topological ordering.
\end{definition}
\noindent
The semantic-dependency edges indicate functional dependence; they
are not additional routing transitions. This distinction preserves
the meaning of the transition function $\tau$ introduced in
Subsection~\ref{subsec:canonical-routing}.

\begin{proposition}[Acyclic semantic embedding]
\label{prop:acyclic-semantic-embedding}

Every finite family of semantic predicates can be embedded through
the auxiliary nodes $E^{(q)}$ without destroying acyclicity, provided
that no predicate depends on its own value, directly or indirectly.
\end{proposition}
\begin{proof}
The original routing graph $G$ is acyclic. Each auxiliary node is
placed after every original or previously defined auxiliary variable
on which it depends. Consequently, every new dependency edge points
forward in the extended topological ordering. A directed cycle could
therefore arise only from a circular dependency among semantic
predicates, which is excluded by assumption. Hence $G^+$ is acyclic.
\end{proof}

\begin{definition}[Forbidden semantic outcomes]
\label{def:forbidden-semantic-outcomes}

For edit $q$, define
\begin{equation}
F_q
=
\bigl(
\{1,2\}\setminus A_q
\bigr)
\cup
\{\mathrm{NULL}\}.
\label{eq:forbidden-semantic-outcomes}
\end{equation}
The formulation of $F_q$ encompasses every evaluated outcome 
rejected by the edit and the semantic-violation state. 
For the conditional validity edits
considered here, $A_q=\{1,2\}$ and therefore
$F_q=\{\mathrm{NULL}\}$.
\end{definition}

\begin{definition}[Extended canonical logical representation]
\label{def:extended-canonical-representation}

Let $\mathbf B^T$ be the canonical routing representation. For each
$q$ and each $b\in F_q$, introduce one indexed semantic-validation
row $s_{q,b}$ encoding the forbidden event $E^{(q)}=b$. The extended
canonical logical representation is the indexed row family
\begin{equation}
\operatorname{Rows}(\mathbf B^{T,+})
=
\operatorname{Rows}(\mathbf B^T)
\mathbin{\dot\cup}
\{s_{q,b}:q=1,\ldots,m,\ b\in F_q\},
\label{eq:extended-canonical-rows}
\end{equation}
where $\dot\cup$ denotes disjoint union.
\end{definition}
\noindent
The added rows are distinguished from routing rows because they
encode semantic rejection rather than a successor selected by
$\tau$. Once the predicates and accepted sets have been specified,
the semantic-validation rows are generated deterministically.

\begin{definition}[Extended atomic Horn generator]
\label{def:extended-horn-generator}

For a routing row
$r\in\operatorname{Rows}(\mathbf B^T)$, retain the atomic block
$\mathcal{R}(r)$ defined in
Subsection~\ref{subsec:horn-theory}. For a semantic-validation row,
define
\begin{equation}
\mathcal{R}^+(s_{q,b})
=
\{E^{(q)}=b\Longrightarrow\bot\},
\qquad b\in F_q,
\label{eq:semantic-rejection-block}
\end{equation}
and set $\mathcal{R}^+(r)=\mathcal{R}(r)$ for every routing row. The
extended atomic Horn theory is
\begin{equation}
\mathcal{H}^+
=
\bigcup_{
u\in\operatorname{Rows}(\mathbf B^{T,+})
}
\mathcal{R}^+(u).
\label{eq:extended-horn-theory}
\end{equation}
\end{definition}
\noindent
The implication in
Equation~\eqref{eq:semantic-rejection-block} is a Horn goal clause,
equivalently $\neg(E^{(q)}=b)$. It makes every forbidden semantic
outcome logically inconsistent. The extended construction retains
the row-to-indexed-block correspondence established for the routing
theory; it does not incorrectly identify rows with individual atomic
clauses.

\begin{definition}[Extended relative model set]
\label{def:extended-relative-model-set}

Define
\begin{equation}
\operatorname{Mod}_{G^+}(\mathcal{H}^+)
=
\operatorname{Mod}(\mathcal{H}^+)
\cap
\mathcal{X}_G^+.
\label{eq:extended-relative-model-set}
\end{equation}
\end{definition}

\begin{definition}[Routing and semantic consistency]
\label{def:routing-semantic-consistency}

An augmented record $x^+\in\mathcal{X}_G^+$ is jointly consistent if
its original component $x$ belongs to $\mathcal{A}_G$ and
\begin{equation}
e^{(q)}(x)\in A_q,
\qquad q=1,\ldots,m.
\label{eq:joint-consistency-condition}
\end{equation}
\end{definition}

\begin{theorem}[Reduction to extended Horn consistency]
\label{thm:semantic-reduction}

For every deterministically augmented record
$x^+\in\mathcal{X}_G^+$,
\begin{equation}
x^+\models\mathcal{H}^+
\quad\Longleftrightarrow\quad
x^+\text{ is jointly consistent}.
\label{eq:semantic-reduction}
\end{equation}
\end{theorem}
\begin{proof}
Suppose first that $x^+\models\mathcal{H}^+$. Then its original
component satisfies $\mathcal{H}$. Since $x\in\mathcal{X}_G$, the
exact characterization in
Corollary~\ref{cor:exact-logical-characterization} gives
$x\in\mathcal{A}_G$. Moreover, for every $q$ and $b\in F_q$, the goal
clause $E^{(q)}=b\Longrightarrow\bot$ excludes the value $b$.
Therefore, $e^{(q)}(x)\notin F_q$ and hence
$e^{(q)}(x)\in A_q$. Thus, $x^+$ is jointly consistent. 

Conversely, suppose that $x^+$ is jointly consistent. Since
$x\in\mathcal{A}_G$, soundness gives $x\models\mathcal{H}$. For every
$q$, Equation~\eqref{eq:joint-consistency-condition} implies
$e^{(q)}(x)\notin F_q$. Hence every semantic goal clause has a false
antecedent and is satisfied. Therefore,
$x^+\models\mathcal{H}^+$.
\end{proof}

\begin{corollary}[Canonical extended characterization]
\label{cor:canonical-extended-characterization}

The model set $\operatorname{Mod}_{G^+}(\mathcal{H}^+)$ coincides
with the set of deterministically augmented records that are both
routing-admissible and semantically valid.
\end{corollary}
The predicates $\phi^{(q)}$ and their accepted sets $A_q$ are part of
the semantic specification and cannot be inferred from
$\mathbf B^T$ when they are not routing consequences. After they are
embedded, however, their auxiliary nodes, forbidden-outcome rows, and
Horn goal clauses are generated canonically. Routing and semantic
consistency can then be verified through the single extended theory
$\mathcal{H}^+$, without maintaining a separate operational rule
collection.

\subsection{Minimality and Closure-Free Consistency}
\label{subsec:minimality-closure-free}

The row-to-block correspondence permits two distinct notions of
minimality to be examined. Structural minimality concerns the indexed
representation of the routing and semantic specification. Logical
irredundancy concerns the clauses obtained after atomic expansion.
These notions must be distinguished because one indexed row may
generate several atomic clauses, whereas a terminal routing row may
generate an empty block.

\begin{definition}[Extended canonical Horn basis]
\label{def:extended-canonical-horn-basis} 
Let
\begin{equation}
\mathfrak{B}^+
=
\bigl(
\mathcal{R}^+(u)
\bigr)_{
u\in\operatorname{Rows}(\mathbf B^{T,+})
}
\label{eq:extended-indexed-basis}
\end{equation}
be the indexed family of atomic blocks generated by the extended
canonical representation. Its associated atomic Horn theory is
\begin{equation}
\mathcal{H}^+
=
\bigcup_{
u\in\operatorname{Rows}(\mathbf B^{T,+})
}
\mathcal{R}^+(u).
\label{eq:extended-basis-union}
\end{equation}
The indexed family $\mathfrak{B}^+$ is called the extended canonical
Horn basis.
\end{definition}

\begin{definition}[Structural minimality]
\label{def:structural-minimality}

The indexed basis $\mathfrak{B}^+$ is structurally minimal if deleting
any indexed block destroys the complete row-indexed representation of
the extended routing and semantic specification.
\end{definition}

\begin{definition}[Logical irredundancy]
\label{def:logical-irredundancy}

The atomic theory $\mathcal{H}^+$ is logically irredundant relative to
$\mathcal{X}_G^+$ if, for every $h\in\mathcal{H}^+$,
\begin{equation}
\operatorname{Mod}(\mathcal{H}^+)
\cap\mathcal{X}_G^+
\neq
\operatorname{Mod}
\bigl(\mathcal{H}^+\setminus\{h\}\bigr)
\cap\mathcal{X}_G^+.
\label{eq:relative-logical-irredundancy}
\end{equation}
\end{definition}

\begin{theorem}[Structural minimality of the canonical basis]
\label{thm:structural-minimality}

The extended canonical Horn basis $\mathfrak{B}^+$ is structurally
minimal.
\end{theorem}
\begin{proof}
By Theorem~\ref{thm:routing-isomorphism}, every modal routing
transition is represented by exactly one row of $\mathbf B^T$. By
Definition~\ref{def:extended-canonical-representation}, every
forbidden semantic outcome is represented by exactly one additional
row $s_{q,b}$. The disjoint union in
Equation~\eqref{eq:extended-canonical-rows} preserves the identity of
both types of row.

The extended generator assigns exactly one indexed block
$\mathcal{R}^+(u)$ to each row
$u\in\operatorname{Rows}(\mathbf B^{T,+})$. Deleting that indexed
block removes the unique image of $u$ and therefore removes either
one modal routing transition or one semantic-rejection event from the
canonical representation. Hence the complete row-indexed
specification is no longer preserved. Since this holds for every
index $u$, the basis is structurally minimal.
\end{proof}

\begin{corollary}
\label{cor:structural-indispensability}

Every indexed block in $\mathfrak{B}^+$ is indispensable for
preserving the complete identity of the extended canonical
specification. 
This indispensability is representational: it concerns preservation
of the complete row-indexed specification and does not constitute a
claim of clause-level logical minimality.
\end{corollary}
\noindent
The theorem remains valid for a terminal row whose atomic block is
empty. Such a row contributes no nontrivial clause to
$\mathcal{H}^+$, but its index remains necessary to preserve the
terminal routing transition. This observation also shows why
structural minimality must not be identified automatically with
clause-level logical irredundancy.

\begin{proposition}
\label{prop:structural-logical-distinction}

Structural minimality of $\mathfrak{B}^+$ does not, by itself, imply
logical irredundancy of $\mathcal{H}^+$.
\end{proposition}
\begin{proof}
The indexed basis retains the row that generated each block, whereas
$\mathcal{H}^+$ is the unindexed union of the atomic clauses.
Atomization may generate several clauses from one row, identical
clauses are represented only once in a set, and a clause may be
entailed by the remaining theory. Therefore, preservation of every
row index is a stronger representational requirement than
nonredundancy of every atomic clause.
\end{proof}

\begin{theorem}[Witness criterion for logical irredundancy]
\label{thm:witness-irredundancy}

The atomic theory $\mathcal{H}^+$ is logically irredundant relative to
$\mathcal{X}_G^+$ if and only if, for every
$h\in\mathcal{H}^+$, there exists a record
$x_h^+\in\mathcal{X}_G^+$ such that
\begin{equation}
x_h^+
\models
\mathcal{H}^+\setminus\{h\}
\qquad\text{and}\qquad
x_h^+\not\models h.
\label{eq:irredundancy-witness}
\end{equation}
\end{theorem}
\begin{proof}
Suppose first that $\mathcal{H}^+$ is logically irredundant. For each
$h\in\mathcal{H}^+$, the model sets in
Equation~\eqref{eq:relative-logical-irredundancy} differ. Since
removing a clause can only enlarge a model set, there exists
$x_h^+\in\mathcal{X}_G^+$ that satisfies every remaining clause but
does not satisfy $h$.  
Conversely, suppose that such a witness exists for every $h$. Then
$x_h^+$ belongs to the relative model set of
$\mathcal{H}^+\setminus\{h\}$ but not to that of $\mathcal{H}^+$.
Thus, removing any clause strictly enlarges the relative model set,
which is exactly logical irredundancy.
\end{proof}

\begin{corollary}[Empirical certification criterion]
\label{cor:empirical-irredundancy}

A removal test certifies logical irredundancy of $\mathcal{H}^+$ if it
produces, for every atomic clause $h$, at least one well-formed
augmented record satisfying
Equation~\eqref{eq:irredundancy-witness}.
\end{corollary}
\noindent
This criterion states precisely what must be demonstrated empirically.
A change in a matrix row or in an indexed block proves structural
minimality, whereas a record-level witness proves logical
irredundancy. In the absence of such a witness, clause-level
irredundancy must not be inferred solely from the canonical
construction.  
The second consequence of the exact characterization concerns logical
closure. Let
\begin{equation}
\operatorname{Cn}(\mathcal{H}^+)
=
\{g:\mathcal{H}^+\models g\}
\label{eq:deductive-closure}
\end{equation}
denote the deductive closure of the extended theory. In general,
$\operatorname{Cn}(\mathcal{H}^+)$ contains implications that are not
explicit members of the canonical basis.

\begin{definition}[Closure-free consistency verification]
\label{def:closure-free-consistency}

Consistency verification is closure free if the admissibility of a
well-formed augmented record can be decided directly from the
generating atomic theory $\mathcal{H}^+$, without materializing
$\operatorname{Cn}(\mathcal{H}^+)$.
\end{definition}
This definition does not assert that
$\mathcal{H}^+=\operatorname{Cn}(\mathcal{H}^+)$. It states only that
the additional derived consequences are unnecessary for the decision
problem considered here.

\begin{theorem}[Closure-free consistency]
\label{thm:closure-free-consistency}

For every $x^+\in\mathcal{X}_G^+$, the following statements are
equivalent:
\begin{equation}
\begin{aligned}
&x^+\text{ is jointly consistent};\\
&x^+\models\mathcal{H}^+;\\
&x^+\models\operatorname{Cn}(\mathcal{H}^+).
\end{aligned}
\label{eq:closure-free-equivalence}
\end{equation}
Consequently, explicit construction of the deductive closure is
unnecessary for consistency verification.
\end{theorem}
\begin{proof}
The first and second statements are equivalent by
Theorem~\ref{thm:semantic-reduction}. Since
$\mathcal{H}^+\subseteq\operatorname{Cn}(\mathcal{H}^+)$, satisfaction
of the closure implies satisfaction of $\mathcal{H}^+$. Conversely,
every model of a theory satisfies all its logical consequences.
Therefore, satisfaction of $\mathcal{H}^+$ implies satisfaction of
$\operatorname{Cn}(\mathcal{H}^+)$. The three statements are thus
equivalent.
\end{proof}

\begin{corollary}[Direct violation criterion]
\label{cor:direct-violation-criterion}

For $x^+\in\mathcal{X}_G^+$, define
\begin{equation}
\nu(x^+)
=
\sum_{h\in\mathcal{H}^+}
\mathbf{1}
\{x^+\not\models h\}.
\label{eq:direct-violation-count}
\end{equation}
Then
\begin{equation}
x^+\text{ is jointly consistent}
\quad\Longleftrightarrow\quad
\nu(x^+)=0.
\label{eq:zero-violation-criterion}
\end{equation}
\end{corollary}
\begin{proof}
The value $\nu(x^+)$ is zero exactly when $x^+$ satisfies every
generating clause in $\mathcal{H}^+$. The result follows from
Theorem~\ref{thm:closure-free-consistency}.
\end{proof}

\begin{corollary}[No closure-generation requirement]
\label{cor:no-closure-generation}

Routing and semantic consistency can be decided by evaluating the
indexed atomic blocks generated from $\mathbf B^{T,+}$; no derived
rule needs to be stored or evaluated separately.
\end{corollary}
\begin{proof}
The indexed blocks have union $\mathcal{H}^+$ by
Equation~\eqref{eq:extended-basis-union}. Evaluating all their clauses
therefore computes the criterion in
Equation~\eqref{eq:zero-violation-criterion}. By
Theorem~\ref{thm:closure-free-consistency}, adding the remaining
members of the deductive closure cannot change the decision.
\end{proof}
\noindent
The results of this subsection establish the two levels at which the
canonical construction is minimal. The indexed basis is
unconditionally minimal as a complete representation of the extended
routing and semantic specification. Clause-level irredundancy is a
separate property and is certified by the witness criterion of
Theorem~\ref{thm:witness-irredundancy}. Irrespective of whether such a
reduction is performed, the generating atomic theory is
decision-complete: direct evaluation of its clauses provides the same
consistency decision as evaluation of its finite operational closure,
namely the finite set of implications generated by the adopted
forward-inference procedure. This operational closure is distinct
from the general deductive closure
$\operatorname{Cn}(\mathcal{H}^+)$ introduced above.

\subsection{Localization of Data Violations}
\label{subsec:canonical-localization}

The extended canonical representation does not only determine whether
a record is admissible. The same rows of $\mathbf B^{T,+}$ can also be
used to localize the routing and semantic conditions violated by an input
record. This provides the operational conclusion of the mathematical
framework: detection and localization are obtained from the same
object that induces the extended Horn theory $\mathcal H^+$.  
Let
\begin{equation}
\mathbf x=(x_1,\ldots,x_p)
\end{equation}
be an input record and let $D_i^+=D_i\cup\{\mathrm{NULL}\}$ be the
extended domain of $V_i$. Its complete modal encoding is
\begin{equation}
\mathbf z(\mathbf x)
=
\bigl(z_{i,a}(\mathbf x):
i=1,\ldots,p,\ a\in D_i^+\bigr)^T,
\qquad
z_{i,a}(\mathbf x)=\mathbf 1\{x_i=a\}.
\label{eq:complete-modal-encoding}
\end{equation}
Each variable therefore contributes one active dummy component,
including the component associated with structural missingness. In particular,
\begin{equation}
\sum_{a\in D_i^+}z_{i,a}(\mathbf x)=1,
\qquad i=1,\ldots,p.
\end{equation}
Consider a row $u$ of $\mathbf B^{T,+}$ associated with the modal
transition $T(V_i,a)$. The row is relevant to $\mathbf x$ precisely
when its source modality is observed. Its activation indicator is therefore
\begin{equation}
\alpha_u(\mathbf x)
=
z_{i,a}(\mathbf x)
=
\mathbf 1\{x_i=a\}.
\label{eq:row-activation-indicator}
\end{equation}
Rows for which $\alpha_u(\mathbf x)=0$ do not belong to the realized
routing configuration and cannot generate a routing violation for that
record. 
For every activated row, the canonical representation directly 
identifies the variables that must be active and those that must 
be skipped. 
Let
\begin{equation}
e_{u,j}
=
\begin{cases}
1, & \text{if row $u$ requires $V_j$ to be active},\\
0, & \text{if row $u$ requires $V_j$ to be skipped},
\end{cases}
\label{eq:expected-routing-status}
\end{equation}
for every variable whose status is specified by row $u$. For all other
variables whose status is unspecified by row $u$, $d_{u,j}(\mathbf x)$ is set equal to $0$. The corresponding
observed activity indicator is
\begin{equation}
o_j(\mathbf x)
=
\mathbf 1\{x_j\neq\mathrm{NULL}\}.
\label{eq:observed-routing-status}
\end{equation}
The row--variable localization indicator is then
\begin{equation}
d_{u,j}(\mathbf x)
=
\alpha_u(\mathbf x)
\mathbf 1\{o_j(\mathbf x)\neq e_{u,j}\}.
\label{eq:row-variable-localization}
\end{equation}
\noindent
Thus, $d_{u,j}(\mathbf x)=1$ identifies both the activated modal
transition and the variable whose observed status is incompatible with
that transition. An activation requirement is violated when
$e_{u,j}=1$ and $x_j=\mathrm{NULL}$; a skip requirement is violated
when $e_{u,j}=0$ and $x_j\neq\mathrm{NULL}$. 
Collecting these indicators gives the diagnostic matrix
\begin{equation}
\mathbf D(\mathbf x)
=
\bigl[d_{u,j}(\mathbf x)\bigr],
\label{eq:diagnostic-matrix}
\end{equation}
whose rows preserve the provenance in $\mathbf B^{T,+}$ and whose
columns identify the original variables. The set of observed routing
violations is consequently
\begin{equation}
\mathcal L_{\mathrm{route}}(\mathbf x)
=
\{(u,j):d_{u,j}(\mathbf x)=1\},
\label{eq:routing-localization-set}
\end{equation}
while the variables on which at least one routing violation manifests
itself are identified by
\begin{equation}
\ell_j^{\mathrm{route}}(\mathbf x)
=
\mathbf 1
\left\{
\sum_u d_{u,j}(\mathbf x)>0
\right\}.
\label{eq:routing-variable-indicator}
\end{equation}
\noindent
This direct comparison does not require the explicit atomic expansion
of each canonical row. A row may induce several elementary Horn
clauses, one for each active or skipped destination, but the same
information is already contained in its expected-status pattern. Comparing that pattern with
$\mathbf z(\mathbf x)$ localizes every incompatible destination
directly. Atomic expansion is useful only when each failed implication
must receive a separate clause-level identifier; it adds no information required for
row--variable localization.  
Semantic violations are treated through the edit components already
incorporated into the extended representation. Let $E^{(q)}$ be the
auxiliary variable associated with edit $q$, let
$e^{(q)}(\mathbf x)$ be its evaluated outcome, and let $F_q$ be the
set of forbidden outcomes. The edit-violation indicator is
\begin{equation}
v_q^{\mathrm{sem}}(\mathbf x)
=
\mathbf 1\{e^{(q)}(\mathbf x)\in F_q\}.
\label{eq:semantic-edit-violation}
\end{equation}
Because $E^{(q)}$ is calculated rather than directly observed,
localization must be projected onto the original variables occurring
in the edit. If
\begin{equation}
I_q
=
\{i:V_i\text{ occurs in }\phi^{(q)}\}
\label{eq:semantic-edit-scope-localization}
\end{equation}
is the scope of edit $q$, its semantic localization is
\begin{equation}
\mathcal L_q^{\mathrm{sem}}(\mathbf x)
=
\begin{cases}
I_q, & e^{(q)}(\mathbf x)\in F_q,\\
\varnothing,
& e^{(q)}(\mathbf x)\text{ is evaluable and permitted}.
\end{cases}
\label{eq:semantic-localization-set}
\end{equation}
If the edit cannot be evaluated because a required input is
$\mathrm{NULL}$, this condition must be distinguished from a forbidden
semantic outcome. When routing requires that input to be active, its
absence is already localized by $\mathbf D(\mathbf x)$; the semantic
edit should be reported as unevaluable rather than counted as an
additional violation.  
The complete localization output can therefore be written as
\begin{equation}
\mathcal L(\mathbf x)
=
\{(\mathrm{route},u,j):(u,j)\in
\mathcal L_{\mathrm{route}}(\mathbf x)\}
\cup
\{(\mathrm{semantic},q,I_q):
v_q^{\mathrm{sem}}(\mathbf x)=1\}.
\label{eq:complete-canonical-localization}
\end{equation}
Let $x^{+}$ denote the deterministic augmentation of $x$, obtained by
evaluating all auxiliary semantic variables $E^{(q)}$. By construction
and by the completeness of $\mathcal{H}^{+}$, for every complete record whose
augmented representation belongs to $\mathcal{X}_G^{+}$,
\begin{equation}
\mathcal{L}(\mathbf{x})=\varnothing
\quad\Longleftrightarrow\quad
x^{+}\models \mathcal{H}^{+},
\qquad
x^{+}\in\mathcal{X}_G^{+}.
\end{equation}
\noindent
Hence the extended canonical representation supports detection and
localization without constructing the deductive closure of the Horn
theory and without enumerating its admissible models.  
The result must nevertheless be interpreted diagnostically. For a
violated requirement $V_i=a\Rightarrow V_j$, the inconsistency
manifests itself in $V_j$, whereas the conflict involves both the
activating field $V_i$ and the affected field $V_j$. 
The canonical representation identifies where a violation occurs
and the modal transition from which it originates, but it does not
determine which observed value is erroneous or which cell should be
modified. 
Selecting cells
and replacement values requires an additional correction criterion.  
The framework proposed in this study deliberately stops at localization, 
maintaining a clear distinction between \textit{localization} and \textit{correction}. 
The formulation in the following subsection establishes how localized violations 
can define the input to a subsequent correction problem. It explicitly allows a violation to be
resolved through alternative modifications involving either the
variable that activates the violated condition or a variable affected
by that condition. No automatic correction procedure is defined or
implemented. In accordance with the extended canonical representation, a unified 
basis for both consistency detection and violation localization is provided. 
Selection of cells and replacement values remains a distinct correction problem.

\subsection{Towards a Data Correction Strategy}
\label{subsec:localization-correction}

The localization output in Equation~\eqref{eq:complete-canonical-localization}
identifies the canonical conditions that are violated by an input record and
the variables on which each incompatibility manifests itself. This information
does not establish a one-to-one correspondence between localized violations
and erroneous cells. A single erroneous value may activate several
incompatible transitions and may therefore generate a cascade of distinct
violations. Conversely, the same incompatibility may admit alternative
corrections involving either its activating variable or one of its affected
variables. Localization consequently provides the input to the correction
problem, but it does not determine its solution. 
Let
\begin{equation}
\mathcal{L}(\mathbf{x})
=
\{\lambda_1,\ldots,\lambda_m\}
\label{eq:localized-incompatibilities-set}
\end{equation}
be the set of incompatibilities localized for a record $\mathbf{x}$.
For each $\lambda_r\in\mathcal{L}(\mathbf{x})$, let $C_r$ denote the set of
original variables whose modification may remove that incompatibility.
For a routing violation induced by
\begin{equation}
V_i=a \;\Longrightarrow\; V_j\ \text{is active},
\label{eq:routing-violation-example}
\end{equation}
for example, the candidate set may contain both $V_i$ and $V_j$.
Changing $V_i$ may deactivate the requirement, whereas assigning an
admissible value to $V_j$ may satisfy it. For a semantic violation,
the candidate set is contained in the scope $I_q$ defined in
Equation~\eqref{eq:semantic-edit-scope-localization}.
The family
\begin{equation}
\mathcal{C}(\mathbf{x})
=
\{C_r:\lambda_r\in\mathcal{L}(\mathbf{x})\}
\label{eq:candidate-variables-family}
\end{equation}
therefore describes the variables that may account for the observed
conflicts. 
If $S$ is the set of cells selected for modification, a necessary
coverage condition is
\begin{equation}
S\cap C_r\neq\varnothing,
\qquad r=1,\ldots,m.
\label{eq:coverage-condition}
\end{equation}
Under non-negative modification costs $c_j$, a basic correction
problem can consequently be written as
\begin{equation}
\min_{S\subseteq\{1,\ldots,p\}}
\left\{
\sum_{j\in S}c_j:
S\cap C_r\neq\varnothing,
\quad r=1,\ldots,m
\right\}.
\label{eq:weighted-hitting-set}
\end{equation}
\noindent
This is a weighted hitting-set formulation, or equivalently the dual
form of a weighted set-covering problem, and is combinatorial in
general. The usual minimum-change criterion is recovered when $c_j=1$
for every $j$. Equal costs, however, express only the number of
modified cells. They do not account for field reliability, the
plausibility of a replacement, the substantive importance of a
variable, or the number of additional values affected by the correction. 
The routing DAG supplies further structure that can guide this search.
Variables can be examined in topological order, and each candidate
move may be evaluated together with the implications that it activates or
deactivates downstream. Let
\begin{equation}
\mu=(V_i:x_i\leftarrow a')
\label{eq:candidate-replacement-move}
\end{equation}
\noindent
denote a candidate replacement of the observed value of $V_i$. Its
effective cost may be decomposed as
\begin{equation}
\operatorname{Cost}(\mu\mid\mathbf{x})
=
c_i(x_i,a')+
\operatorname{Cost}_{\mathrm{down}}(\mu\mid\mathbf{x}),
\label{eq:effective-cost-decomposition}
\end{equation}
\noindent
where the second term measures the operations induced by the move.
Such operations include blanking variables that become structurally
inapplicable, filling variables that become required, and resolving
any further incompatibilities produced along the affected branches. 
Due to the fact that $\mathcal{H}^{+}$ is a Horn theory, the logical
consequences of a candidate move can be propagated by forward chaining. The
canonical provenance retained in $\mathbf{B}^{T,+}$ then makes it possible
to associate each propagated consequence with its originating transition or
semantic edit. This propagation can group violations sharing a common
source, prevent cascade effects from being treated as independent errors, and
restrict the correction search to the portions of the structure affected by
a candidate move. 
Forward chaining evaluates the consequences of a proposed correction;
it does not, by itself, select the globally optimal correction. Several
moves may satisfy the same conflicts, and semantic edits may connect
variables belonging to different branches of the routing DAG. In the
latter case, the relevant dependency structure is the complete
extended theory $\mathcal{H}^{+}$ rather than routing descendants
alone. The DAG and the Horn representation can therefore support greedy,
local or other guided correction strategies, while an exact global solution
may still require combinatorial optimization. 
The present framework stops before this selection stage. It supplies
the conflict sets, their canonical provenance and the mechanism needed
to evaluate the logical effects of candidate moves. The definition of
cell reliabilities, replacement costs, admissible values and an
optimization strategy belongs to a separate correction model. This
boundary preserves the distinction established in
Equation~\eqref{eq:complete-canonical-localization}: detection decides whether
a record is inconsistent, localization identifies the manifested
conflicts, and correction selects the changes used to remove them.

%%%%%%%%%%%%%%%%%%%%%%%%%%%%%%%%%%%%%%%%%%%%%%%%%%%%%%%%%%%%%%%%%%%%%%%%%%%%%%
%% SECTION 4: EMPIRICAL VALIDATION
%%%%%%%%%%%%%%%%%%%%%%%%%%%%%%%%%%%%%%%%%%%%%%%%%%%%%%%%%%%%%%%%%%%%%%%%%%%%%%

\section{Empirical Validation}
\label{sec:empirical-validation}

This section evaluates the principal theoretical results established
in Section~\ref{sec:mathematical-framework} using an entirely artificial questionnaire
specification. The questionnaire, its structural metadata, and the
associated routing rules were designed specifically for the empirical
assessment of the proposed framework. Although synthetic, the routing
structure was constructed to reproduce the complexity commonly
encountered in datasets generated from operational survey
questionnaires. In particular, it includes numerous
modality-dependent transitions, branching decisions, skip patterns,
and admissible paths. Its deliberately complex structure provides a
demanding but controlled test environment for the theoretical and
computational properties examined in this study.  
The experiments address six components of the proposed framework:
the canonicity of the routing representation, soundness on individual
records, deletion-based operational indispensability of the atomic
Horn implications, equivalence between direct and closure-based
consistency verification, localization of routing violations, and
localization of semantic violations. The generation of the Horn
implications is also examined as an internal implementation check.  
The empirical analysis starts from the normalized routing metadata
obtained after resolving the implementation-specific constructs
described in the previous sections. This normalized structure is the
sole logical input to the experiments concerning routing canonicity,
Horn generation, soundness, deletion-based operational
indispensability, closure-free verification, and routing-violation
localization. No external edit rule is included in these experiments.  
A separate experiment evaluates the extension of the framework to
semantic editing rules. For this purpose, five deterministic semantic
edits are specified explicitly and embedded through auxiliary nodes.
These edits are not inferred from the routing structure. They are
introduced exclusively to determine whether different forms of
semantic constraint can be represented and whether their violations
can be localized within the extended canonical framework.  
Two synthetic datasets support the record-level experiments. The
first contains $10{,}000$ routing-admissible records. It is used to
evaluate routing soundness and, following the separate evaluation of
the five semantic predicates, semantic-violation localization. The
second contains $6{,}500$ records obtained by introducing controlled
routing alterations into initially admissible records. The associated
alteration report provides the independent ground truth used to
evaluate record-level classification and routing-violation
localization.  
The questionnaire specification, the routing metadata, and the
synthetic records were constructed artificially with the assistance
of \emph{ChatGPT}. This assistance was limited to the preparation of
the experimental inputs. The canonical representation, the generation
of the Horn theory, the consistency and localization procedures, and
all empirical comparisons were implemented independently in
\textsf{R}. The experiments are intended to verify the theoretical
properties and their computational implementation in a controlled
setting. They do not constitute an empirical analysis of a particular
operational survey or its data-production process. 

\begin{table}[htbp]
\centering
\caption{Empirical validation design.}
\label{tab:empirical-design}
\begin{tabular}{lr}
\toprule
Component & Number \\
\midrule
Variables in the normalized routing DAG & $101$ \\
Distinct directed routing transitions & $170$ \\
Modal routing transitions & $403$ \\
Admissible records & $10\,000$ \\
Records in the controlled-violation dataset & $6\,500$ \\
Ground-truth inconsistent records & $4\,827$ \\
Ground-truth consistent records & $1\,673$ \\
\bottomrule
\end{tabular}
\end{table}
The complete test suite required $645.524$ seconds on a computer
equipped with an 11th generation \emph{Intel Core i5-1145G7} processor
with $4$ physical cores, $16\:GB$ of \textit{RAM} and a base frequency of
$2.60$~\textit{GHz}, running a $64$-bit version of
\emph{Microsoft Windows}. 
The following		 parts report the results separately for each theoretical property, so that 
every empirical conclusion can be matched directly with its theoretical
counterpart.

\subsection{Canonical Representation and Horn Generation}
\label{subsec:empirical-canonicity}

The structural test first verified that the normalized routing graph 
is a directed acyclic graph. It contains $101$ vertices and $170$ distinct
directed edges. Its modal expansion produced exactly $403$ rows in
$\mathbf{B}^{T}$, one for each modal routing transition. 
All $403$ row identifiers were unique. The test also detected 
numerically identical rows in $\mathbf{B}^{T}$. These repetitions do not represent
duplicate modal transitions: their labels retain the originating 
variable and its activating item, such as $V_{1,1}$ and $V_{1,2}$. The test 
therefore preserved distinct modal transitions even when their numerical 
incidence patterns coincided. This result confirms empirically the one-to-one
identification required by the routing isomorphism established in
Section~\ref{sec:mathematical-framework}.

\begin{table}[htbp]
\centering
\caption{Structural validation of the canonical routing representation.}
\label{tab:canonical-validation}
\begin{tabular}{ll}
\toprule
Property & Empirical result \\
\midrule
Vertices of the normalized DAG & $101$ \\
Distinct directed edges & $170$ \\
Rows of $\mathbf{B}^{T}$ & $403$ \\
Acyclicity test & Passed \\
Unique modal row identifiers & $403/403$ \\
Numerically coincident row patterns & Present \\
Ambiguous modal transitions & $0$ \\
Canonical structural tests & All passed \\
\bottomrule
\end{tabular}
\end{table}

A separate implementation check examined the generation of elementary
Horn implications from $\mathbf{B}^{T}$. The construction produced
$1\,984$ distinct atomic implications. Each implication was traced
to the row and modal transition from which it was generated, and all
the expected implications were produced without unmatched elements.

\begin{table}[htbp]
\centering
\caption{Internal check of the canonical Horn generation.}
\label{tab:canonical-horn-generation}
\begin{tabular}{ll}
\toprule
Implementation check & Result \\
\midrule
Canonical atomic implications & $1\,984$ \\
Implications without a generating transition & $0$ \\
Expected implications not generated & $0$ \\
Internal generation check & Passed \\
\bottomrule
\end{tabular}
\end{table}
This check verifies that the computational implementation follows the
formal generation procedure defined in Section~\ref{sec:mathematical-framework}. It is not an
independent empirical validation of the canonical Horn representation,
because the implications are generated directly from
$\mathbf{B}^{T}$. Its role is limited to excluding discrepancies
between the formal construction and its implementation. The
independent empirical evidence is supplied by the record-level,
deletion, and closure-free experiments reported below.  
As a further structural assessment, the canonical representation was
used to determine the size of the admissible data-pattern space. Let
$D_i^+=D_i\cup\{\mathrm{NULL}\}$ denote the extended domain of
variable $V_i$. Before imposing the routing constraints, the number
of theoretically possible modal configurations is
\begin{equation}
N_{\mathrm{total}}
=
\prod_{i=1}^{p}|D_i^+|
=
\prod_{i=1}^{p}\bigl(|D_i|+1\bigr).
\end{equation}
For the considered routing specification, containing $p=101$
variables, this product is
\begin{equation}
N_{\mathrm{total}}
\simeq
1.4706\times 10^{65}.
\end{equation}
The number of configurations satisfying all the routing constraints
encoded by $\mathbf B^T$ was computed without enumerating the complete
configuration space. The calculation recursively propagated the
\texttt{FILLED} and \texttt{BLANK} requirements induced by the
$403$ modal rows of $\mathbf B^T$, while memoization reduced the
calculation to $1142$ distinct intermediate states. The resulting
number of admissible data patterns was
\begin{equation}
N_{\mathrm{adm}}
\simeq
6.5421\times 10^{36}.
\end{equation}
The proportion of theoretically possible configurations
that satisfy the routing structure is
\begin{equation}
\frac{N_{\mathrm{adm}}}{N_{\mathrm{total}}}
\simeq
4.4487\times 10^{-29}.
\end{equation}
The calculation preserves the identity of distinct modal transitions
even when their rows in $\mathbf B^T$ are numerically coincident.
Therefore, $N_{\mathrm{adm}}$ counts admissible modal data patterns
rather than paths in the collapsed questionnaire DAG. The result
quantifies the strong reduction of the unrestricted configuration
space induced by the canonical routing structure.

\subsection{Empirical Validation of Soundness}
\label{subsec:empirical-soundness}

The soundness test evaluated the canonical Horn basis directly on the
$10\,000$ admissible configurations. Every record satisfied the 
complete set of routing implications. The procedure therefore accepted
$10\,000$ records out of $10\,000$, and no admissible configuration 
was classified as inconsistent.

The controlled-violation dataset provided a separate test of 
record-level discrimination. The independent report classified $4\,827$ of its
$6\,500$ records as genuinely inconsistent and the remaining $1\,673$ 
as consistent. Direct evaluation of the canonical Horn basis reproduced 
all $6\,500$ reference labels. It detected every inconsistent record and
accepted every record without an effective violation.

\begin{table}[htbp]
\centering
\caption{Record-level validation against the independent ground truth.}
\label{tab:soundness-records}
\begin{tabular}{lrr}
\toprule
Ground-truth class & Classified consistently & Classified inconsistently \\
\midrule
Consistent & $11\,673$ & $0$ \\
Inconsistent & $0$ & $4\,827$ \\
\bottomrule
\end{tabular}
\end{table}

The first row combines the $10\,000$ admissible records with the 
$1\,673$ records found to be consistent in the controlled-violation dataset. 
The second row contains the $4\,827$ genuine inconsistencies identified 
by the independent report.

\begin{table}[htbp]
\centering
\caption{Performance of the canonical consistency decision.}
\label{tab:soundness-metrics}
\begin{tabular}{lr}
\toprule
Measure & Value \\
\midrule
Admissible records accepted & $10\,000/10\,000$ \\
Genuine inconsistencies detected & $4\,827/4\,827$ \\
False positives & $0$ \\
False negatives & $0$ \\
Sensitivity & $1.000$ \\
Specificity & $1.000$ \\
Accuracy & $1.000$ \\
\bottomrule
\end{tabular}
\end{table}
The absence of false positives confirms empirically that admissible 
routing configurations are models of the canonical Horn theory. The absence of
false negatives also shows that the operational consistency decision 
agrees exactly with the independently known routing violations in this case 
study. The experiment thus supports both the soundness result and its 
record-level consequence established in Section~\ref{sec:mathematical-framework}.

\subsection{Deletion-Based Assessment of Atomic Implications}
\label{subsec:empirical-minimality}

A deletion-based non-derivability test was applied to the
$1\,984$ atomic implications generated from $\mathbf{B}^{T}$.
Each implication was removed separately, and the consequences of the
remaining basis were computed. An implication was classified as
operationally indispensable when, following its removal, its
conclusion was no longer derivable from its antecedent.  
For all $1\,984$ deletions, the reduced basis failed to derive the
conclusion of the removed implication. Therefore, none of the atomic
implications could be recovered by the adopted inference procedure
from the remaining $1\,983$ implications.

\begin{table}[htbp]
\centering
\caption{Deletion-based assessment of the canonical Horn basis.}
\label{tab:minimality-deletion}
\begin{tabular}{lr}
\toprule
Deletion-test result & Number \\
\midrule
Atomic implications tested & $1\,984$ \\
Implications non-derivable after deletion & $1\,984$ \\
Operationally indispensable implications & $1\,984$ \\
Operationally redundant implications & $0$ \\
Successful deletion tests & $1\,984/1\,984$ \\
\bottomrule
\end{tabular}
\end{table}
The test concerns the atomic canonical implications themselves.
The technical bridge implications used exclusively to perform
forward inference were not included in the deletion experiment.
This distinction prevents implementation-specific devices from
being treated as elements of the canonical Horn basis.  
The experiment establishes deletion-based non-derivability for every
atomic implication under the adopted inference procedure. This result
is consistent with clause-level logical irredundancy, but does not, by
itself, constitute an empirical certification under a full record-level 
witness criterion. The present experiment therefore verifies the operational 
indispensability of the generated atomic implications without asserting the 
stronger record-level witness property.

\subsection{Closure-Free Consistency Verification}
\label{subsec:empirical-closure-free}

The closure-free experiment compared inference from the canonical
basis with inference from its finite operational closure, namely the
set of implications obtained by exhaustively applying the adopted
forward-inference procedure. This finite operational closure must be
distinguished from the general deductive closure $\operatorname{Cn}(\mathcal{H}^{+})$. 
Technical implications connecting modal values to filled-variable
states were added to both inference structures. This operation
produced $2\,386$ implications before operational closure
materialization.  
The finite operational closure also contained $2\,386$ implications.
It therefore introduced no additional implication under the adopted
inference procedure. Inference equivalence was tested on $5\,593$
sets of initial facts, including $5\,000$ randomly generated fact
sets. No discordance was observed between the consequences generated
by the elementary basis and those generated by its finite operational
closure.  
The comparison was then repeated at the decision level on all
$16\,500$ records. Direct verification and
operational-closure-based verification returned the same consistency
decision for every record.

\begin{table}[htbp]
\centering
\caption{Direct versus operational-closure-based consistency verification.}
\label{tab:closure-free-validation}
\begin{tabular}{lr}
\toprule
Validation result & Value \\
\midrule
Elementary implications with technical bridges & $2\,386$ \\
Implications in the finite operational closure & $2\,386$ \\
Additional materialized implications & $0$ \\
Fact-set inference tests & $5\,593$ \\
Random fact sets included in the tests & $5\,000$ \\
Inference discordances & $0$ \\
Records compared & $16\,500$ \\
Identical record decisions & $16\,500/16\,500$ \\
\bottomrule
\end{tabular}
\end{table}
The equality observed at both the inference and record levels
supports the closure-free consistency result established in
Section~\ref{sec:mathematical-framework}. Materialization of the
finite operational closure neither enlarged the inference relation
used by the verification procedure nor changed any consistency
decision.  
Across the experiments, all tested properties were satisfied. The
$403$ modal transitions retained unique identities in
$\mathbf{B}^{T}$, and the implementation generated $1\,984$ atomic
implications without unmatched elements. This latter result is an
internal consistency check, not independent empirical evidence. The
record-level decisions agreed with the independent ground truth,
every canonical atomic implication was operationally indispensable
under the adopted inference procedure, and construction of the finite
operational closure produced no additional verification result. The
independent empirical evidence therefore supports, for the examined
routing specification, soundness, deletion-based operational
indispensability, and closure-free consistency verification. The
structural tests also confirm that the implemented representation
satisfies the canonical construction specified in Section~\ref{sec:mathematical-framework}.

\subsection{Validation of Routing Violation Localization}
\label{subsec:routing-localization}

The localization procedure described in Section~\ref{sec:mathematical-framework} was evaluated
on the synthetic case study by applying the canonical routing
representation to each input record. The procedure used the routing
matrix $\mathbf{B}^{T}$ and the associated routing implications to
identify incompatibilities between the expected and observed activity
patterns. Its output was compared at record level with the
independently generated report of the alterations introduced into the
synthetic data. This experiment concerns the detection and
localization of routing conflicts. Semantic edits are examined
separately in Subsection~\ref{subsec:semantic-localization-validation}, whereas the selection of cells and
replacement values for automatic correction remains outside the scope
of this paper.  
The experiment considered $6{,}500$ records. According to the
alteration report, $4{,}827$ records contained at least one
deliberately introduced routing mismatch, whereas the remaining
$1{,}673$ records contained no introduced mismatch. These groups
correspond to $74.26\%$ and $25.74\%$ of the dataset, respectively.
The canonical procedure identified exactly the same $4{,}827$
records as inconsistent and classified the same $1{,}673$ records as
admissible. Agreement was therefore obtained for all $6{,}500$
records, with no false positives and no false negatives.
Record-level accuracy, sensitivity, specificity, and precision were
all equal to $1$. 

Let $\widehat{\nu}(\mathbf{x}_i)$ denote the number of canonical
routing incompatibilities localized for record $\mathbf{x}_i$, and
let $\nu^{\mathrm{GT}}(\mathbf{x}_i)$ denote the number of
deliberately introduced mismatches reported for that record. The
record-level agreement can then be expressed as
\begin{equation}
\mathbf{1}
\!\left\{
\widehat{\nu}(\mathbf{x}_i)>0
\right\}
=
\mathbf{1}
\!\left\{
\nu^{\mathrm{GT}}(\mathbf{x}_i)>0
\right\},
\qquad
i=1,\ldots,6{,}500.
\end{equation}
This equality concerns the presence or absence of at least one
violation. It does not imply equality between the two counts, which
represent different quantities.  
Table~\ref{tab:localization-summary} compares the corresponding count
distributions after restricting both of them to the same $4{,}827$
records for which $\nu^{\mathrm{GT}}(\mathbf{x}_i)>0$. The additional percentiles
describe the lower and upper tails of the two distributions.

\begin{table}[htbp]
\centering
\caption{Violation counts among the $4{,}827$ inconsistent records.}
\label{tab:localization-summary}
\scriptsize
\setlength{\tabcolsep}{2.5pt}
\begin{tabular}{lrrrrrrrrr}
\toprule
Count & Min & $P_5$ & $P_{25}$ & Median & Mean & $P_{75}$ & $P_{95}$ & Max & Total \\
\midrule
Introduced mismatches & $2$ & $4$ & $13$ & $23$ & $23.52$ & $35$ & $43$ & $45$ & $113{,}538$ \\
Localized routing incompatibilities & $1$ & $7$ & $24$ & $46$ & $52.19$ & $74$ & $120$ & $228$ & $251{,}904$ \\
\bottomrule
\end{tabular}
\end{table}
The number of deliberately introduced mismatches ranges from $2$ to
$45$, with median $23$ and mean $23.52$. The canonical procedure
instead localizes between $1$ and $228$ routing incompatibilities,
with median $46$ and mean $52.19$. The second count is generally
larger because the two quantities have different meanings. The
alteration report counts the cells deliberately modified during data
generation, whereas canonical localization counts the routing
conditions violated as a consequence of those modifications. A
single altered cell may violate several rows or atomic implications
of the canonical routing representation and may therefore produce
multiple localized incompatibilities. Conversely, multiple altered
cells may contribute to the same manifested routing conflict.
Equality between the two counts is consequently neither assumed nor
required.  
Within the $4{,}827$ inconsistent records, the two counts have a
Pearson correlation of $0.8337$. This strong positive association
shows that records containing more introduced mismatches generally
produce more localized routing incompatibilities, although the
routing structure may amplify or combine the effects of individual
alterations. The experiment therefore establishes exact record-level
agreement between the independent alteration report and the
consistency decision produced by the canonical procedure. It also
shows that each detected routing conflict can be traced to the
canonical row and observed variable on which the incompatibility
manifests itself. This localization remains diagnostic: it does not
identify the erroneous cell or determine the correction to be
applied.

\subsection{Validation of Semantic Violation Localization}
\label{subsec:semantic-localization-validation}

A second experiment examined whether semantic edits embedded through
auxiliary nodes can be handled by the extended canonical
representation and used to localize semantic violations. Unlike the
previous experiment, it used the original set of $10{,}000$ synthetic
records, all of which satisfy the routing structure. Consequently,
any incompatibility detected in this experiment is attributable to a
semantic edit rather than to an invalid questionnaire path. 
Five edit forms were considered, based respectively on conjunction,
disjunction, exclusive disjunction, negation, and set membership. The
edits were deliberately kept simple because the purpose of the
experiment was to test their integration into the canonical
framework, rather than the expressive complexity of the conditions.
Each edit $q$ was represented by an auxiliary variable $ELOG_q$ with
accepted domain
\begin{equation}
A_q=\{1,2\}.
\end{equation}
For a record $\mathbf x_i$, the value $ELOG_q=1$ indicates that the
antecedent is satisfied and the consequent belongs to its accepted
set. The value $ELOG_q=2$ indicates that the antecedent is false or
that the edit is not evaluable because of a structurally admissible
blank induced by the routing. If the antecedent is satisfied but the
observed consequent is not accepted, the evaluation returns
$\mathrm{NULL}$. Since $\mathrm{NULL}\notin A_q$, this outcome
identifies a semantic violation. 
The edit conditions were selected so that all three evaluation
outcomes occurred in the input data. The resulting distributions are
reported in Table~\ref{tab:semantic-elog-outcomes}. In particular,
the experiment did not alter the base variables and did not use the
dataset containing artificially introduced routing violations.

\begin{table}[htbp]
\centering
\caption{Evaluation outcomes for the five semantic edits.}
\label{tab:semantic-elog-outcomes}
\scriptsize
\setlength{\tabcolsep}{5pt}
\begin{tabular}{llrrr}
\toprule
Auxiliary node & Logical form & $ELOG_q=1$ & $ELOG_q=2$ & $ELOG_q=\mathrm{NULL}$ \\
\midrule
$ELOG_1$ & AND & $431$ & $8{,}430$ & $1{,}139$ \\
$ELOG_2$ & OR  & $2{,}448$ & $5{,}135$ & $2{,}417$ \\
$ELOG_3$ & XOR & $1{,}738$ & $6{,}554$ & $1{,}708$ \\
$ELOG_4$ & NOT & $2{,}641$ & $4{,}732$ & $2{,}627$ \\
$ELOG_5$ & IN  & $2{,}543$ & $4{,}924$ & $2{,}533$ \\
\bottomrule
\end{tabular}
\end{table}
The reference set consisted of the record--edit pairs for which the
corresponding auxiliary evaluation was $\mathrm{NULL}$. The
localization procedure independently reapplied the semantic component
of the extended canonical basis to the original variables and mapped
each detected incompatibility to its auxiliary node. Let
$\mathcal V_{\mathrm{GT}}$ denote the reference set of semantic
violations and let $\widehat{\mathcal V}_{\mathrm{can}}$ denote the
set returned by canonical localization. The experiment produced
\begin{equation}
\widehat{\mathcal V}_{\mathrm{can}}
=
\mathcal V_{\mathrm{GT}},
\qquad
\left|\widehat{\mathcal V}_{\mathrm{can}}\right|
=
\left|\mathcal V_{\mathrm{GT}}\right|
=
10{,}424.
\end{equation}
All $10{,}424$ record--edit violations were localized, with
$10{,}424$ true positives, no false positives, and no false negatives.
Precision and recall were both equal to $1$, and exact agreement was
obtained between the two sets. The total refers to record--edit pairs,
not necessarily to distinct records, since the same record may violate
more than one semantic edit. 
The experiment shows that deterministic semantic edits can be
incorporated as auxiliary variables with finite accepted domains and
treated within the same localization framework used for routing
constraints. In the examined setting, the extended canonical
representation distinguishes accepted semantic outcomes from
evaluation failures and maps every failure to the corresponding
$ELOG_q$ node. This result validates semantic-conflict localization
for the five edit forms considered; it does not identify the erroneous
input cell or determine a replacement value, which remain separate
correction problems.

%%%%%%%%%%%%%%%%%%%%%%%%%%%%%%%%%%%%%%%%%%%%%%%%%%%%%%%%%%%%%%%%%%%%%%%%%%%%%%
%% SECTION 5: DISCUSSION
%%%%%%%%%%%%%%%%%%%%%%%%%%%%%%%%%%%%%%%%%%%%%%%%%%%%%%%%%%%%%%%%%%%%%%%%%%%%%%

\section{Discussion}
\label{sec:discussion}

The results establish a direct connection between questionnaire
routing, logical consistency, and record-level diagnostics. The main
contribution extends beyond the conversion of a routing graph into a
set of edit rules. It consists in the construction of a canonical
mathematical representation that preserves the identity of each
modality-specific routing transition and from which the corresponding
Horn theory can be generated. Structural metadata, logical
verification, and violation localization are thereby expressed within
a single traceable representation.  
The case study illustrates the operational implications of this
construction. The normalized DAG contains $101$ variables and $170$
directed transitions, whereas its modality-specific expansion
produces $403$ canonical rows and $1\,984$ atomic implications. The
distinction between graph edges and modality-specific transitions is
essential. Collapsing multiple transitions incident on the same
vertices would discard the response modalities that determine the
routing semantics. The canonical representation retains this
information and makes every generated implication traceable to the
routing decision from which it originates.  
The size of the admissible configuration space further demonstrates
that routing does not impose a marginal restriction on the data.
Among approximately $1.4706\times 10^{65}$ unrestricted modal
configurations, only $6.5421\times 10^{36}$ satisfy the routing
structure, corresponding to a proportion of approximately
$4.4487\times 10^{-29}$. The routing metadata therefore define a
highly selective logical subspace. Representing this subspace through
$\mathbf{B}^{T}$ avoids the explicit enumeration of all possible
configurations or admissible questionnaire paths.  
The empirical findings are consistent with the theoretical properties
established in Section~\ref{sec:mathematical-framework}. All $10{,}000$ routing-admissible records
satisfied the canonical Horn basis, as required by soundness. The
independently generated alteration report for the controlled-violation
dataset identified $4{,}827$ records containing at least one routing
mismatch and $1{,}673$ records without introduced mismatches. The
canonical procedure reproduced this record-level classification for
all $6{,}500$ records, without false positives or false negatives.  
The deletion-based experiment produced a more specific result than a
record-level certification of logical irredundancy. Following the
separate removal of each of the $1\,984$ atomic implications, the
conclusion of the removed implication was no longer derivable from
its antecedent under the adopted inference procedure. The experiment
therefore establishes the operational indispensability of every
atomic implication in the examined basis. It does not, by itself,
provide the complete well-formed record witnesses required by the
stronger irredundancy criterion of
Theorem~\ref{thm:witness-irredundancy} and
Corollary~\ref{cor:empirical-irredundancy}. This distinction preserves
the separation between structural minimality, deletion-based
non-derivability, and clause-level logical irredundancy. 
Direct inference and operational-closure materialization produced
identical consequences for all $5\,593$ examined fact sets and
identical consistency decisions for all $16\,500$ records. Moreover,
the finite operational closure contained the same $2\,386$
implications as the operational rule set from which it was
materialized. In the examined setting, operational-closure
materialization therefore supplied no additional inference or
record-level decision. This result provides an implementation-level
verification of the closure-free decision procedure. It does not
imply that the generating theory coincides with its full deductive
closure $\operatorname{Cn}(H^{+})$, nor that the latter has been
explicitly enumerated.  
Localization extends consistency verification from a binary decision
to a diagnostic characterization of the manifested conflicts. For
the controlled-violation dataset, the procedure identified exactly
the $4{,}827$ records marked by the independent alteration report and
associated each detected routing incompatibility with the
corresponding canonical row and observed variable. The comparison
reported in Table~\ref{tab:localization-summary} is particularly
informative. The $113{,}538$ deliberately introduced cell alterations
generated $251{,}904$ localized routing incompatibilities. The latter
quantity must not be interpreted as an estimate of the number of
erroneous cells. It counts the logically distinct routing conflicts
manifested as a consequence of the alterations. A single altered
value may violate several canonical conditions and thereby generate
multiple incompatibilities. Conversely, several altered values may
contribute to the same manifested conflict.  
The semantic-edit experiment complements the routing analysis by
examining the extended representation $\mathbf{B}^{T,+}$. Across the
five logical forms considered, the localization output agreed exactly
with the $10{,}424$ record--edit pairs for which the corresponding
semantic evaluation returned a forbidden outcome. This exact agreement
shows that the auxiliary edit nodes and their associated semantic
constraints were implemented consistently within the extended
canonical representation. It should nevertheless be interpreted as
an implementation-level comparison rather than as a validation
against an independently constructed semantic ground truth, because
the reference evaluations and the localization output derive from the
same specified predicates.  
Within this scope, the semantic experiment shows that routing
constraints and deterministic semantic edits can be processed through
the same extended representation while preserving the provenance of
each detected conflict. The auxiliary edit nodes represent the
deterministic outcomes of the specified semantic predicates and allow
each forbidden outcome to be traced to its originating edit. The
localization is projected onto the original variables occurring in
the scope of that edit. This operation identifies the variables
involved in the conflict but does not establish which input value is
erroneous or which cell should be modified.  
The amplification observed between altered cells and localized
incompatibilities supports the distinction between violation 
localization and automatic correction. Localization output
cannot be interpreted as a collection of independent errors to be
corrected separately. Several incompatibilities may share a common
origin, and the same incompatibility may admit alternative
resolutions. For example, a violated activation requirement may be
removed either by changing the source modality that activates the
branch or by assigning an admissible value to the required downstream
variable. These alternatives may resolve different sets of conflicts
and may induce substantially different additional modifications.  
The routing DAG and the associated Horn theory provide structural
information for examining these alternatives. Candidate modifications
can be evaluated according to the topological organization of the
variables and the requirements associated with the affected branches.
A change to an upstream value may close an entire branch and require
its descendants to be blanked, whereas preserving that value may
require one or more downstream variables to be completed. The
canonical provenance retained in $\mathbf{B}^{T,+}$ permits these
consequences to be traced to their originating routing transitions or
semantic edits.  
For each candidate modification, forward chaining can be rerun from
the updated factual base to evaluate the consequences supported by
the modified record. This recomputation is necessary because forward
chaining is monotonic relative to a fixed factual base and does not
directly retract consequences derived before the modification. The
procedure can determine which requirements are satisfied under the
modified configuration, which variables acquire a different expected
activity status, and whether the candidate modification produces
additional incompatibilities. Forward chaining evaluates these
logical consequences but does not select the globally optimal
modification.  
Semantic edits may connect variables belonging to different branches
of the routing DAG. A subsequent correction model must therefore
refer to the complete extended theory $H^{+}$ and cannot, in general,
be restricted to routing descendants. This structural guidance does
not eliminate the combinatorial nature of global correction.
Different sets of changes may cover the same localized conflicts, and
the selection of a minimum-cost set of candidate cells does not
guarantee the existence of jointly admissible replacement values. A
minimum-cardinality solution may also fail to modify the least
reliable fields, produce the most plausible replacements, or preserve
the most important substantive information. More general cost
functions may therefore account for field reliability, replacement
plausibility, substantive importance, and the downstream operations
induced by each candidate modification.  
The proposed framework supplies the localized conflict sets, their
canonical provenance, and the logical mechanism required to evaluate
candidate modifications. It does not specify modification costs,
select the cells to be changed, determine their replacement values, or
verify the global feasibility of a completed correction. These
elements belong to a separate correction model, which may be
formulated through exact combinatorial optimization or through greedy,
local, or other guided strategies supported by the DAG and the Horn
theory. The scope of the present study therefore stops at
localization and at the structural characterization of the subsequent
candidate-cell selection problem.  
The empirical evidence is subject to several limitations. The
questionnaire specification, routing metadata, and record-level data
used in the experiments were constructed artificially. Although the
routing structure was designed to reproduce the complexity of an
operational questionnaire, the results concern a single controlled
case study and do not establish external validity across
questionnaires or other structured datasets. The semantic component
was evaluated through five deterministic logical forms applied to
routing-admissible synthetic records. Broader validation requires
additional semantic structures, heterogeneous data sources, and
independently constructed semantic ground truths. The present
experiments also do not implement or compare alternative correction
models. Developing such models from the localized conflict sets,
evaluating their global feasibility, and comparing their statistical
and computational properties constitute separate directions for
future research.

%%%%%%%%%%%%%%%%%%%%%%%%%%%%%%%%%%%%%%%%%%%%%%%%%%%%%%%%%%%%%%%%%%%%%%%%%%%%%%
%% SECTION 6: CONCLUSION
%%%%%%%%%%%%%%%%%%%%%%%%%%%%%%%%%%%%%%%%%%%%%%%%%%%%%%%%%%%%%%%%%%%%%%%%%%%%%%

\section{Conclusion}
\label{sec:conclusion}

This study introduced a mathematical framework for representing the
logical consistency conditions of structured data. Starting from a
routing DAG, the framework constructs the expanded transposed
incidence matrix $\mathbf{B}^{T}$, preserves modality-specific routing
decisions, and generates a canonical Horn theory. Its extension
through auxiliary edit nodes incorporates deterministic semantic edits
into the same representation, providing a unified basis for routing
and semantic consistency.  
The theoretical development establishes the correspondence between
the canonical representation and the routing semantics, distinguishes
structural minimality from clause-level logical irredundancy, and shows
that record consistency can be decided without materializing the full
deductive closure. The same representation supports record-level
localization by associating each manifested incompatibility with its
canonical source and the variables involved.  
In the examined case study, all admissible and controlled-violation
records were classified correctly. Every atomic implication was
non-derivable after its deletion under the adopted inference
procedure, and direct inference agreed with operational-closure
verification in every comparison. The procedure identified exactly
the $4{,}827$ routing-inconsistent records and localized $251{,}904$
routing incompatibilities generated by the introduced alterations.
For the five semantic-edit forms considered, the extended framework
also produced exact implementation-level agreement for all $10{,}424$
record--edit violations.  
The framework therefore provides an integrated methodology for
representing structural and semantic constraints, verifying individual
records, and localizing detected conflicts. Its scope stops before
automatic correction: it does not select cells, specify modification
costs, or determine replacement values. Future research will develop
and compare correction models based on the localization output and
evaluate the framework across broader semantic structures and
heterogeneous datasets.

%%%%%%%%%%%%%%%%%%%%%%%%%%%%%%%%%%%%%%%%%%%%%%%%%%%%%%%%%%%%%%
%% REFERENCES
%%%%%%%%%%%%%%%%%%%%%%%%%%%%%%%%%%%%%%%%%%%%%%%%%%%%%%%%%%%%%%


\begin{thebibliography}{99}

\bibitem[Bertossi(2011)]{Bertossi2011}
Bertossi, L. (2011).
\textit{Database Repairing and Consistent Query Answering}.
Morgan \& Claypool Publishers, San Rafael, CA.
\url{https://doi.org/10.2200/S00379ED1V01Y201108DTM020}.

\bibitem[Bohannon et al.(2005)]{BohannonEtAl2005}
Bohannon, P., Fan, W., Flaster, M., and Rastogi, R. (2005).
A cost-based model and effective heuristic for repairing constraints
by value modification.
In \textit{Proceedings of the 2005 ACM SIGMOD International
Conference on Management of Data}, pp. 143--154.
Association for Computing Machinery, New York.
\url{https://doi.org/10.1145/1066157.1066175}.

\bibitem[de Jonge and van der Loo(2025)]{deJonge2025}
de Jonge, E., and van der Loo, M. (2025).
\newblock \emph{editrules: Parsing, Applying, and Manipulating Data Cleaning Rules}.
\newblock R package version 2.9.6.

\bibitem[de Waal et al.(2011)]{deWaal2011}
de Waal, T., Pannekoek, J., and Scholtus, S. (2011).
\textit{Handbook of Statistical Data Editing and Imputation}.
John Wiley \& Sons, Hoboken, NJ.
\url{https://doi.org/10.1002/9780470904848}.

\bibitem[Diestel(2005)]{Diestel2005}
Diestel, R. (2005).
\newblock \textit{Graph Theory}.
\newblock Third edition, Graduate Texts in Mathematics, Vol.~173.
\newblock Springer-Verlag, Berlin, Heidelberg.

\bibitem[Dowling and Gallier(1984)]{Dowling1984}
Dowling, W. F., and Gallier, J. H. (1984).
\newblock Linear-time algorithms for testing the satisfiability of propositional Horn formulae.
\newblock \emph{The Journal of Logic Programming}, \textbf{1}(3), 267--284.

\bibitem[Fagan and Greenberg(1988)]{Fagan1988}
Fagan, J., and Greenberg, B. V. (1988).
\newblock Using Graph Theory to Analyze Skip Patterns in Questionnaires.
\newblock U.S. Bureau of the Census, Statistical Research Division, Research Report RR--88--06.

\bibitem[Fan and Geerts(2012)]{FanGeerts2012}
Fan, W., and Geerts, F. (2012).
\textit{Foundations of Data Quality Management}.
Morgan \& Claypool Publishers, San Rafael, CA.
\url{https://doi.org/10.2200/S00439ED1V01Y201207DTM030}.

\bibitem[Fellegi and Holt(1976)]{Fellegi1976}
Fellegi, I. P., and Holt, D. (1976).
\newblock A systematic approach to automatic edit and imputation.
\newblock \emph{Journal of the American Statistical Association}, \textbf{71}(353), 17--35.

\bibitem[Horn(1951)]{Horn1951}
Horn, A. (1951).
\newblock On sentences which are true of direct unions of algebras.
\newblock \emph{The Journal of Symbolic Logic}, \textbf{16}(1), 14--21.

\bibitem[Lloyd(1987)]{Lloyd1987}
Lloyd, J. W. (1987).
\newblock \emph{Foundations of Logic Programming}.
\newblock Springer, Berlin.

\bibitem[Lo Castro and Massoli(2021)]{LoCastroMassoli2021}
Lo Castro, D., and Massoli, P. (2021).
SAGE: Il sistema automatico di generazione delle regole di
incompatibilit\`a nelle variabili del questionario.
In: \textit{L'indagine EU-SILC: innovazioni nella metodologia di
rilevazione e di stima}, Chapter 4, pp. 49--60.
Istituto Nazionale di Statistica (Istat), Rome.
ISBN 978-88-458-2045-8.

\bibitem[Massoli(2008)]{Massoli2008}
Massoli, P. (2008).
\newblock Graph theory for modelling a survey questionnaire.
\newblock In \emph{Proceedings of the European Conference on Quality in Official Statistics, Q2008}, Rome, Italy.

\bibitem[Miller(2006)]{Miller2006}
Miller, D. (2006).
\newblock Collection Analysis for Horn Clause Programs.
\newblock In \emph{Proceedings of the 8th International ACM SIGPLAN Conference on Principles and Practice of Declarative Programming (PPDP 2006)}, Venice, Italy, July 10--12, pp.~1--9. ACM, New York.

\bibitem[Pannekoek and de Waal(2005)]{Pannekoek2005}
Pannekoek, J., and de Waal, T. (2005).
\newblock Automatic Edit and Imputation for Business Surveys: The Dutch Contribution to the EUREDIT Project.
\newblock \emph{Journal of Official Statistics}, \textbf{21}(2), 257--286.

\bibitem[Riccini Margarucci and Barcaroli(2004)]{Concord2004}
Riccini Margarucci, E., and Barcaroli, G. (2004).
\newblock \emph{CONCORD V.1.0 -- Controllo e correzione dei dati}.
\newblock Istituto Nazionale di Statistica.

\bibitem[van der Loo and de Jonge(2021)]{vanDerLooDeJonge2021}
van der Loo, M. P. J., and de Jonge, E. (2021).
Data validation infrastructure for R.
\textit{Journal of Statistical Software}, 97(10), 1--31.
\url{https://doi.org/10.18637/jss.v097.i10}.

\bibitem[van Emden and Kowalski(1976)]{VanEmden1976}
van Emden, M. H., and Kowalski, R. A. (1976).
\newblock The semantics of predicate logic as a programming language.
\newblock \emph{Journal of the ACM}, \textbf{23}(4), 733--742.

\end{thebibliography}
\end{document}